 \PassOptionsToPackage{sort&compress}{natbib}
\documentclass[5p,twocolumn,times,number,nopreprintline]{elsarticle}

\usepackage{placeins}

\usepackage{amssymb}
\usepackage{lipsum}
\usepackage{lineno}
\usepackage{datetime2}
\usepackage{xcolor} 
\usepackage{makecell}
\usepackage{multirow}
\PassOptionsToPackage{hyphens}{url}\usepackage{hyperref} 

\newcommand{\rmd}{\mathrm{d}}

\newcommand{\sipmmodel}{S14160-1315PS}
\newcommand{\sipmnumber}{16,620}
\newcommand{\sipmnumberapprox}{\ensuremath{\sim}17,000}

\newcommand{\Vop}{\ensuremath{V_{\rm op}}}
\newcommand{\Vbd}{\ensuremath{V_{\rm bd}}}
\newcommand{\VbdIV}{\ensuremath{V_{\rm bd}^{\rm IV}}}
\newcommand{\VbdIVrelder}{\ensuremath{V_{\rm bd}^{\rm IV,\, rd}}}
\newcommand{\VbdIVsecder}{\ensuremath{V_{\rm bd}^{\rm IV,\, 2d}}}
\newcommand{\VbdIVthrder}{\ensuremath{V_{\rm bd}^{\rm IV,\, 3d}}}
\newcommand{\VbdIVinvder}{\ensuremath{V_{\rm bd}^{\rm IV,\, id}}}
\newcommand{\VbdIVparfit}{\ensuremath{V_{\rm bd}^{\rm IV,\, par.}}}
\newcommand{\VbdIVtanfit}{\ensuremath{V_{\rm bd}^{\rm IV,\, tan.}}}
\newcommand{\VbdSPS}{\ensuremath{V_{\rm bd}^{\rm SPS}}}

\begin{document}

\begin{frontmatter}



\title{An Automated Characterization Setup for High-Volume Quality Control of Silicon Photomultipliers}



\author[Ornl]{Friederike Bock}
\author[Debre1]{Pal Bozsik}
\author[YaleWL]{Helen Caines}
\author[BNL]{Oleg Eyser}
\author[YaleWL]{Prakhar Garg\corref{cor1}}
\ead{prakhar.garg@yale.edu}
\cortext[cor1]{Corresponding author}
\author[Debre1]{Balazs Gyongyosi}
\author[YaleWL]{Ryan Hamilton}
\author[Ornl]{Oskar Hartbrich}
\author[YaleWL,Hopkins]{Jesse Y. Lior}
\author[YaleWL,CFNS]{Isaac Mooney}
\author[YaleWL]{Michael Nguyen}
\author[Debre1]{Levente Akos Pirint}
\author[YaleWL]{Emily Pottebaum}
\author[Debre1,Debre2]{Balazs Ujvari}

\affiliation[YaleWL]{organization={Wright Lab, Physics Department, Yale University},
            city={New Haven},
            postcode={06520}, 
            state={CT},
            country={USA}
}

\affiliation[CFNS]{organization={Center for Frontiers in Nuclear Science, Stony Brook University},
            city={Stony Brook},
            postcode={11794}, 
            state={NY},
            country={USA}
}

\affiliation[Hopkins]{organization={Hopkins School},
            city={New Haven},
            postcode={06511}, 
            state={CT},
            country={USA}
}
            
\affiliation[Debre1]{organization={Department of Data Science and Visualization, Faculty of Informatics, University of Debrecen}
, addressline={Kassai 28}, city={Debrecen}, postcode={4028}, country={Hungary}
}

\affiliation[Debre2]{organization={HUN-REN Institute for Nuclear Research}
, addressline={Bem ter 18/c}, city={Debrecen}, postcode={4026}, country={Hungary}
}

\affiliation[BNL]{organization={Brookhaven National Laboratory},
            city={Upton},
            postcode={11973}, 
            state={NY},
            country={USA}
}

\affiliation[Ornl]{organization={Oak Ridge National Laboratory},
            city={Oak Ridge},
            postcode={37830}, 
            state={TN},
            country={USA}
}

\begin{abstract} 
We present an automated characterization setup
that tests a full tray of 460 silicon
photomultipliers (SiPMs) without operator
intervention. The setup consists of a temperature-controlled dark box, a pulsed LED source, a custom
FPGA-based digitizer, and a robotic probe head with camera-based alignment. Breakdown voltages are extracted from both single-photon spectra (SPS) and current-voltage (IV) curves. Six methods for extracting the breakdown voltage from 
IV curves are compared. Measurements of 
\sipmnumberapprox\ Hamamatsu \sipmmodel\ SiPMs show 
highly correlated breakdown voltage values from the SPS and IV methods, with $\geq$ 95\% within $\pm$50 mV of the tray average.  Additionally, an automated imaging system with CNN\textendash based segmentation is presented for quantifying 
surface imperfections and external debris. This system was originally designed to assist with the quality-control 
campaign for SiPMs that will be used in the 
Longitudinally-segmented Forward Hadronic 
Calorimeter (LFHCal) of the ePIC detector at the 
Electron-Ion Collider. The LFHCal is a steel-scintillator sampling calorimeter read out in 
transversely and longitudinally separated 
segments. It utilizes a SiPM-on-tile concept which 
allows high readout granularity with low dead 
space between scintillator tiles. The LFHCal will 
use approximately 600,000 SiPMs, of which at 
least 5\% need to be characterized for quality assurance. This task is made feasible by the robotic setup, which tests a 
full tray in a single unattended run.
 
\end{abstract}



\begin{keyword}
Silicon photomultiplier \sep Breakdown voltage \sep Quality control \sep
Convolutional neural network \sep Hadronic calorimeter \sep
Electron-Ion Collider \sep ePIC detector



\end{keyword}

\end{frontmatter}



\section{Introduction} 
\label{introduction}
As silicon photomultipliers (SiPMs) have matured as a technology and
decreased in cost, their use in new applications has been
enabled~\cite{Buzhan:2003,Renker:2006,Renker:2009,Gundacker:2020sipm}. High-granularity calorimetry in particular benefits from their fine segmentation, high photon detection efficiency (PDE), and insensitivity to magnetic fields, which allow for separation of adjacent showers, reduction of pileup, resilience against scintillator light-yield degradation, and operation in the fringe magnetic field of a detector's solenoidal magnet ~\cite{Simon:2018xzl,CMS:2017jpq}. Pioneering applications in this area include the CALICE Analog Hadron Calorimeter (AHCAL) prototype~\cite{CALICE:2010fpb} which operated in test beams at CERN and Fermilab from 2006 to 2009, and the planned replacement of the CMS endcap calorimeter with the High-Granularity Calorimeter (HGCAL) starting data taking in LHC Run 4 in 2030~\cite{FernandezPerezTomei:2024xid,Amendola:2026uxk}. \par
However, the realization of detectors with thousands to millions of SiPMs represents a difficult challenge from a production, testing, instrumenting, and construction perspective. One significant improvement has been made by the development of SiPMs which are sensitive in the blue-light range emitted by plastic scintillators, eliminating the need for a wavelength-shifting (WLS) fiber. The SiPM can now be placed in a dimple on a scintillating tile (``SiPM-on-tile'' design), simplifying assembly and relaxing the requisite SiPM positioning tolerances~\cite{Simon:2018xzl}. Another improvement has been in the reliability of the more recent SiPM models from the predominant manufacturer, Hamamatsu (with T2K demonstrating failure below the per mille level~\cite{T2K:2011qtm} for example). Their production is also very uniform, allowing for the possibility of randomly selecting and testing some percentage of the total intended for deployment. Even so, with planned detectors using on the order of $10^{5}$ to $10^{6}$ SiPMs, automated procedures for testing the uniformity of operating parameters and reliability of the devices are necessary. Large-scale SiPM test campaigns have been reported for the T2K near
detectors~\cite{Yokoyama:2008hq}, the CALICE SiPM-on-tile hadron calorimeter~\cite{Heuchel:2022zkn}, and the Mu2e calorimeter~\cite{Atanov:2018uyx}. Here we present an independently developed robotic setup that non-destructively characterizes full trays of SiPMs without
operator intervention or need for PCB mounting. This setup was developed for a detector at the upcoming Electron-Ion Collider (EIC) but can also be used in other settings. The ease of obtaining large samples of SiPM measurements via this setup enables quantitative comparison of SiPM characteristics. In this work, for example, we focus on extracting and contrasting several methods for determining breakdown voltage~\cite{Bonanno:2014tan,Hamamatsu:2022spec,Simonetta:2016gzu,Garutti:2014bya,Li2012:par, Dinu2017:par,Nagy:2016mfv,Chmill:2016msk}.\par

\begin{figure*}[ht!]
    \centering
    \includegraphics[width=0.8\linewidth]{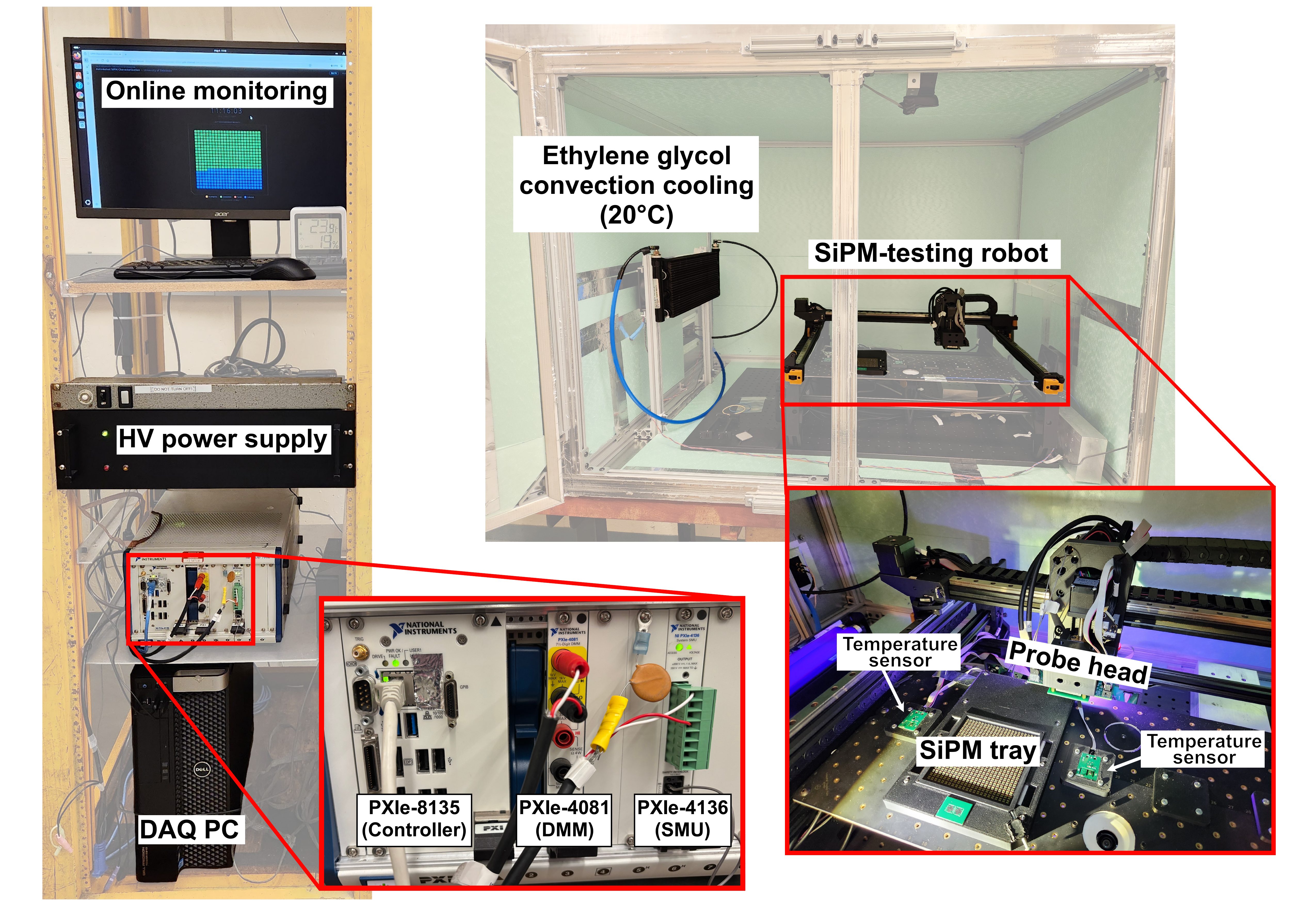}
    \caption{The automated test setup at Yale University's Wright Laboratory. The individual components are described in Sec.~\ref{sec:Automated_setup}.}
    \label{fig:setup_photo_labeled}
\end{figure*}

The Electron-Proton/Ion Collider (ePIC) detector, 
to be located at the upcoming EIC, will use high-energy electron-ion collisions to answer questions 
about the origin of nucleon spin and mass, image 
the 3D structure of nucleons, and study the 
modification of parton densities in cold nuclear matter 
~\cite{Accardi:2012qut,AbdulKhalek:2021gbh, 
Willeke:2021ymc,ePIC:2026esr}. The Longitudinally-segmented Forward Hadronic Calorimeter (LFHCal) is a steel-scintillator
sampling calorimeter~\cite{Bock:2022lwp} located in the forward (hadron-going) region of
the detector~\cite{Klest:2024xlm}. Designed for
containment and precision measurement of hadron
showers, the LFHCal requires fine spatial
resolution with transverse and longitudinal segmentation. To achieve this, the LFHCal will consist of more than 8,700 5\,cm$^2$ towers each with 60 SiPM-on-tile layers, requiring the production of $\sim$600,000 SiPMs. A significant fraction (5\%) of the total number of SiPMs must be checked to ensure consistency of operating characteristics, such as breakdown voltage, and physical characteristics, such as surface imperfections. This quality control (QC) campaign is the initial use case for which we developed the automated setup for efficient characterization of several thousand SiPMs. 

In Section~\ref{sec:Automated_setup}, we give an overview of the setup.
Section~\ref{sec:SiPM_Characterization_parameters} describes the
characterization procedures, and Section~\ref{sec:systematics} discusses the
systematic uncertainties of the setup and analysis. Section~\ref{sec:results} presents the
breakdown voltage results and compares the different extraction methods.
Section~\ref{sec:opticalscan} describes the automated optical inspection of
the SiPM surfaces, and Section~\ref{sec:conclusions} gives a summary and
conclusions. Additional details on the third derivative method are provided in~\ref{appendix:third_derivative}.

\section{Automated Setup}
\label{sec:Automated_setup}
\begin{figure*}[ht!]
    \centering
    \includegraphics[width=0.95\linewidth]{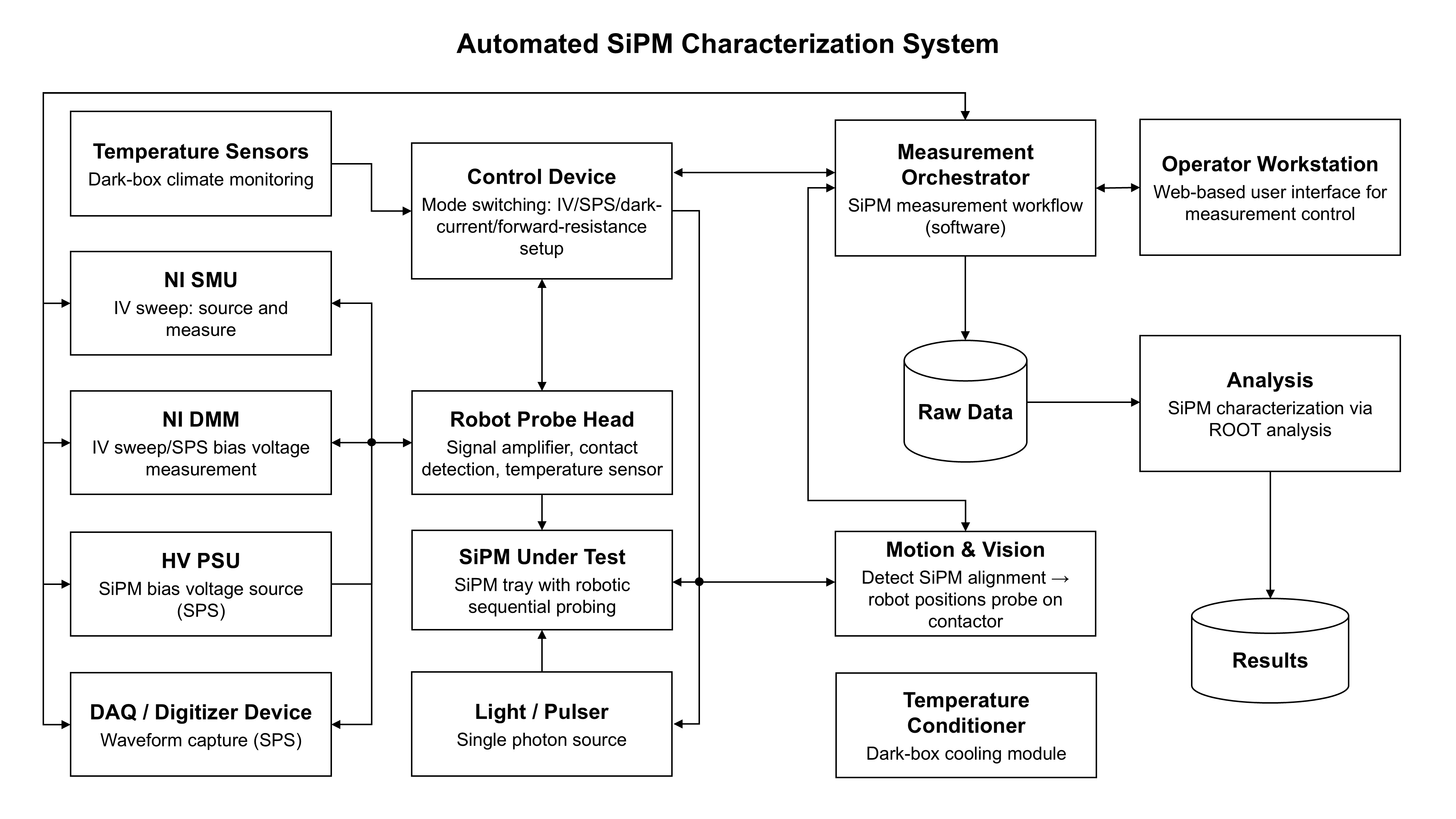}
    \caption{Flow chart diagram of the test setup and its subsystems.}
    \label{fig:tester_DAQ}
\end{figure*}

The testing setup, which is shown in Fig.~\ref{fig:setup_photo_labeled}, characterizes a full tray of 460 SiPMs in a single unattended run. Its subsystems and the connections between them are summarized in Fig.~\ref{fig:tester_DAQ}. The mechanical and optical components (Sec.~\ref{subsec:setup_hardware}) position the probe head at each SiPM inside a temperature-controlled dark box; the electronics and instrumentation (Sec.~\ref{subsec:setup_electronics}) bias the SiPM and record its current and waveforms; lastly, the software (Sec.~\ref{subsec:setup_software}) sequences the measurements and provides the operator interface.

\subsection{Mechanical and Optical Components}
\label{subsec:setup_hardware}

\subsubsection{Dark Box and Temperature Control}
\label{subsec:dark_box}
\begin{figure}[ht!]
    \centering    \includegraphics[width=0.95\linewidth]{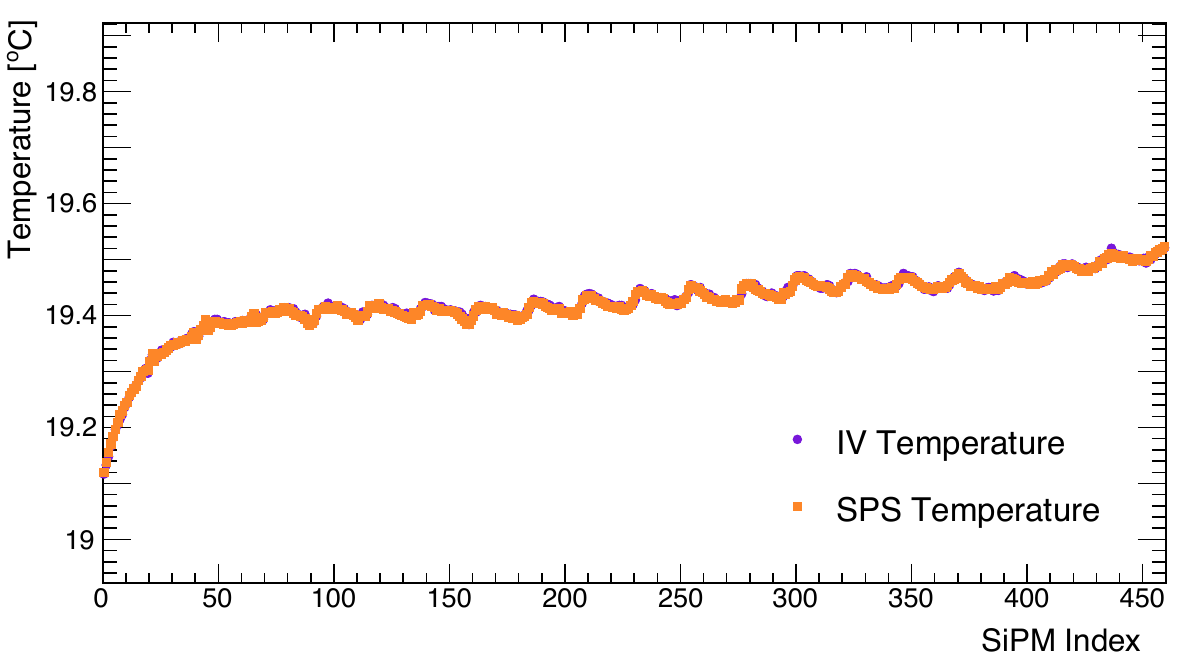}
    \caption{Typical temperature profile of the cooled dark box during a SiPM test run. The temperature drifts by about 0.4$^\circ$C over the run and is recorded for each measurement to correct the breakdown voltage.}    \label{fig:temperature_uniformity}
\end{figure}

The robot, probe head, tray, and light source are housed in a sheet-metal enclosure. The enclosure provides a light-tight environment, so that only the controlled LED source illuminates the SiPMs during the single-photon spectrum (SPS) and current-voltage (IV) measurements (Sec.~\ref{subsec:SPS_breakdown} and Sec.~\ref{subsec:IV_breakdown_determination}, respectively). The metal walls also form a Faraday cage, shielding the amplifier chain and the low-current measurements from electromagnetic pickup. The inner walls are
lined with 2.5~cm thick moisture-resistant polystyrene foam insulation sheets, which thermally isolate the interior from the room. SiPM characteristics are temperature dependent, so the temperature within the enclosure is controlled by glycol convection to a desired set point, and the temperature is recorded throughout a run by Texas Instruments TMP117M digital sensors, the accuracy of which is given in Tab.~\ref{tab:tech_specs}. Fig.~\ref{fig:temperature_uniformity} shows an example of the average of two temperatures recorded by sensors on either side of the tray during the IV and SPS measurements of each SiPM in a tray. After an initial rise of about 0.3$^\circ$C during measurement of the first $\sim$50 SiPMs, the temperature drifts slowly upward by a further 0.1$^\circ$C over the remainder of the roughly 17-hour run, remaining between 19.1$^\circ$C and 19.5$^\circ$C throughout. Superimposed on this drift is a small cyclic 
pattern, which we attribute to the heat 
generated by the translation motors and other electronic components as they move the probe head between SiPMs. The measured temperature curves have been very consistent across all trays tested so far, remaining stable within the sensor uncertainty.

\subsubsection{SiPM Tray}
\label{subsec:sipm_tray}
The SiPMs under test are placed in a tray that holds all 460 devices in a fixed grid, held upside-down so that the contact pads face the robot head. The tray is located inside the light-tight dark box, isolating the sensors from ambient light. The robot sequentially probes each SiPM, so that the whole tray is characterized in a single automated run. Each measurement result is associated with the tray position and the device identifier for traceability.

\subsubsection{Robot and Vision Alignment}
\label{subsec:robot}
The robot is a customized Opulo LumenPnP V4 pick-and-place machine~\cite{PNP-robot}, a three-axis Cartesian robot that carries the probe head and moves it between the SiPMs on the tray. Its controller runs Marlin firmware and is commanded by a dedicated robot service through high-level motion requests. The robot lowers the probe head onto the SiPM under test, holds it in contact during the measurement, and lifts it before moving to the next position.

To align the probe head with the contact pads (located on the back of the SiPM as shown in Fig.~\ref{fig:sample_sipm_photo}), a camera images the tray, and the resulting image is processed to determine the position and orientation of each SiPM 
relative to the expected grid. Using a calibrated camera-to-probe offset, the robot moves the probe head precisely onto the contact pads of the selected SiPM. This automatic alignment compensates for placement tolerances of the devices in the tray and makes the sequential, hands-off probing of a full tray reproducible.

\subsubsection{Probe Head}
\label{subsec:probe_head}
The probe head establishes the electrical connection to the SiPM under test through spring-loaded (pogo-pin) contacts. It hosts the front-end signal amplifier, placed as close as possible to the sensor to preserve the fast single-photon signals and reduce noise pickup. A contact detection circuit verifies the electrical connection before biasing the device, preventing invalid measurements. A built-in temperature sensor in the head monitors the temperature of the electronic components.

\subsubsection{Light Source}
\label{subsec:light_source}
SiPM waveform acquisition is synchronized with a pulsed light source which provides low-intensity, few-photon illumination of the SiPM under test. Its intensity is adjusted such that only a small number of photons are detected per pulse, producing a well-resolved SPS.  Adjustable continuous illumination is applied during the IV measurement.

\subsection{Electronics and Instrumentation}
\label{subsec:setup_electronics}

\subsubsection{HV Power Supply}
\label{subsec:hv_psu}
The high-voltage power supply provides the stable bias voltage for the SiPM during the SPS measurements. It biases the device above breakdown at a set of overvoltages selected by the orchestrator. Low ripple and noise of the supply are essential, as voltage fluctuations directly translate into gain variations. The applied voltage is monitored by the DMM.

\subsubsection{Custom Digitizer}
\label{subsec:digitizer}
The digitizer records the amplified SiPM waveforms during the SPS measurements. Acquisition is triggered synchronously with the light pulser, and the signal is integrated in a defined time window to build the charge spectrum. The recorded waveforms are stored as raw data for offline analysis. 

The custom digitizer card consists of two main components: a custom-designed and developed printed circuit board (PCB) equipped with three analog-to-digital converters (ADCs) and a field-programmable gate array (FPGA) card. The TVP7002 ADC, developed by Texas Instruments for video applications, is a three-channel, 8/10-bit converter with a programmable sampling frequency ranging from 110 to 165 megasamples per second (MSPS). In the present setup, it operates at 10-bit resolution and a sampling rate of 125 MSPS. The TVP7002 provides three independent digitization channels, each with individual control over clamping, gain, and offset. It also features an 8-bit programmable gain control and a 1024-step programmable offset control.

The custom-developed PCB incorporates appropriate input protection circuits and output level converters to adapt the signal levels from 3.3 V to 1.5 V for the RAM connectors. In addition to the power supply units, the board includes per-channel calibration circuits and reference integrated circuits.

The FPGA card is a SimpliVity OmniCube 510-000003 server accelerator. The card integrates storage, computing, and networking functionalities into a single, scalable platform. In the digitizer system, the RAM connector pins are repurposed to interface with the ADCs. Each ADC channel provides a 10-bit parallel data bus, resulting in 30 data lines for the three ADC channels, together with one clock signal per ADC and additional I\textsuperscript{2}C buses for calibration and configuration.

The data acquisition (DAQ) system, comprising the ADC and FPGA cards, was installed in a PC. The 64 samples of each pulse are temporarily stored in the memory of the FPGA (in 64 kByte blocks, 512 of each) and transferred to the server memory buffer. From the memory buffer the data are stored in ROOT file format.

\begin{table}[ht!]
    \centering
    \fontsize{9.5pt}{13pt}\selectfont
    \begin{tabular}{c|c|c}
        \hline
        Device & Specification & Value \\
        \hline
        \multirow{4}{*}{\makecell{SMU \\ (PXIe\textendash 4136)}} & Voltage Range & 0\textendash 200 V \\
        & Current Limit & 1 mA \\
        & Voltage Accuracy & 0.025\% + 20 mV \\
        & Current Accuracy & 0.03\% + 120 nA \\
        \hline
        \multirow{2}{*}{\makecell{DMM \\ (PXIe\textendash 4081)}} & Voltage Range & 0\textendash 100 V \\
        & Voltage Accuracy & 0.0026\% + 2.5 mV \\
        \hline
        \multirow{3}{*}{\makecell{DAQ \\ (Custom Design)}} & Voltage Range & 0\textendash 1 V \\
        & Resolution & 10 bit \\
        & Sampling Rate & 125 MSPS \\
        \hline
        \makecell{Temp. Sensors \\ (TI TMP117M)} & Accuracy & $\pm 0.2\,^\circ$C \\
        \hline
    \end{tabular}
    \caption{Technical specifications of the DAQ system.}
    \label{tab:tech_specs}
\end{table}

\subsubsection{IV Instrumentation: NI SMU and DMM}
\label{subsec:iv_instrumentation}
The IV characterization is performed with a National Instruments (NI) PXIe chassis that houses a PXIe-8135 embedded controller, a PXIe-4136 SMU and a PXIe-4081 digital multimeter (DMM); their specifications are listed in Tab.~\ref{tab:tech_specs}~\cite{PXI}. A dedicated NI service on the controller drives the instruments and communicates with the orchestrator through an API interface; the orchestrator sends the list of bias voltages and the current limit, checks the state of the measurement, and retrieves the measured data once the sweep is finished.

The SMU sweeps the bias voltage across the SiPM in reverse or forward direction while simultaneously measuring the current with high sensitivity. The DMM provides high-precision voltage measurements: it monitors the actual bias voltage applied to the SiPM during both the IV sweep and the SPS measurements. Its high resolution allows the effective operating voltage to be determined accurately, which is required for the precise extraction of the breakdown voltage and overvoltage-dependent parameters. The readings are recorded together with the corresponding measurement data.

\subsubsection{Control Device}
\label{subsec:control_device}
The control device switches the signal and 
bias routing between the different 
measurement configurations. Depending on the 
selected mode, it connects the SiPM to the source-measure unit (SMU) for the IV sweep to the bias supply and amplifier chain for SPS or dark-current measurements, or to a forward-resistance measurement that verifies the electrical contact. Mode switching is controlled by the measurement orchestrator (described below) 
so that all measurement types are performed on the same device without re-contacting it. 
This avoids repeated mechanical contacting and keeps the contact conditions identical across the measurement types. See 
Tab.~\ref{tab:tech_specs} for technical specifications of the DAQ system.

\subsection{Software and Operation}
\label{subsec:setup_software}

\subsubsection{Measurement Orchestrator}
\label{subsec:orchestrator}
The measurement orchestrator is the central software component that executes the complete SiPM characterization procedure. It sequences the individual measurement steps -- positioning, contact verification, IV sweep, SPS acquisition -- for every device on the tray without operator intervention. For more details on these measurements, see Sec.~\ref{sec:SiPM_Characterization_parameters}. 
The orchestrator communicates with the instrument, robot, and data-acquisition services through a message-based interface, which keeps the hardware drivers decoupled from the measurement logic. It also stores the raw data together with the measurement metadata and the monitored environmental conditions for later analysis.

\begin{figure}[ht!]
  \centering
  \includegraphics[width=\columnwidth]{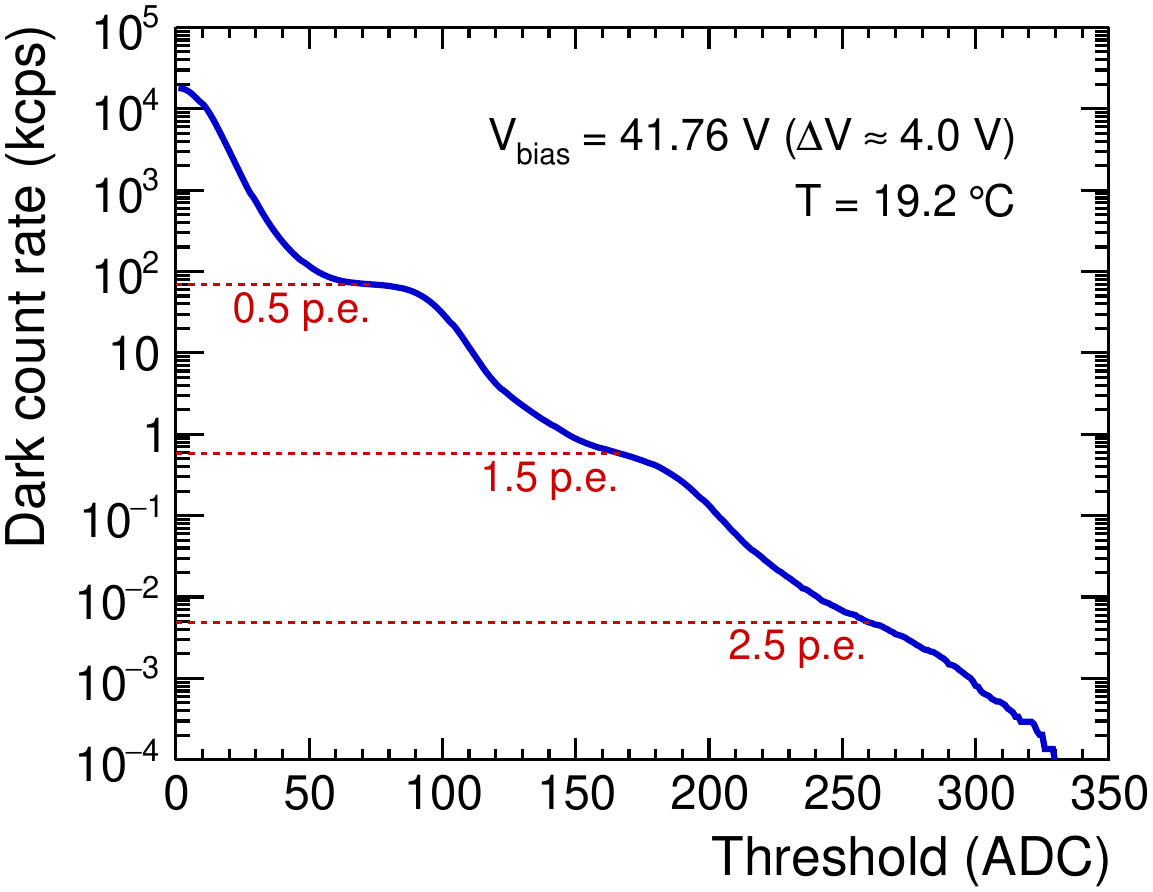}
  \caption{Example dark-count staircase for one SiPM: 
  rate of threshold crossings as a function of the threshold applied offline to the pulse amplitude above baseline, at $V_\mathrm{bias} = 41.76$\,V (overvoltage $\Delta V \approx 4.0$\,V) and $T = 19.2\,^\circ$C, summed over six acquisitions (about 44\,s of live time). The dashed lines mark the rates at the 0.5, 1.5 and 2.5\,p.e.\ thresholds.}
  \label{fig:staircase}
\end{figure}

The software also supports dark-current and dark-count rate measurements, which were not part of this campaign and will be discussed in more detail in future work. For the dark current, the SiPM is routed to the SMU with all light sources off and the current is measured 3\,V below and 4\,V above the IV breakdown voltage (Sec.~\ref{subsec:IV_breakdown_determination}). The dark-count rate is measured with the digitizer in the same signal configuration as the SPS measurement (Sec.~\ref{subsec:SPS_breakdown}), with the LED pulser at zero intensity so that it only provides a random trigger. The SiPM is biased 3.4\,V above the IV breakdown voltage, which, given the offset of about 0.6\,V between the IV and SPS breakdown voltages (Sec.~\ref{sec:results}), corresponds to an overvoltage of about 4\,V. The digitizer records $10^6$ windows of 1024 samples (8.2\,$\mu$s at 125\,MSPS), and counting threshold crossings above the baseline gives the dark count staircase, an example of which is shown in Fig.~\ref{fig:staircase}.

\begin{figure*}[ht!]
    \centering
   \includegraphics[width=0.95\linewidth]{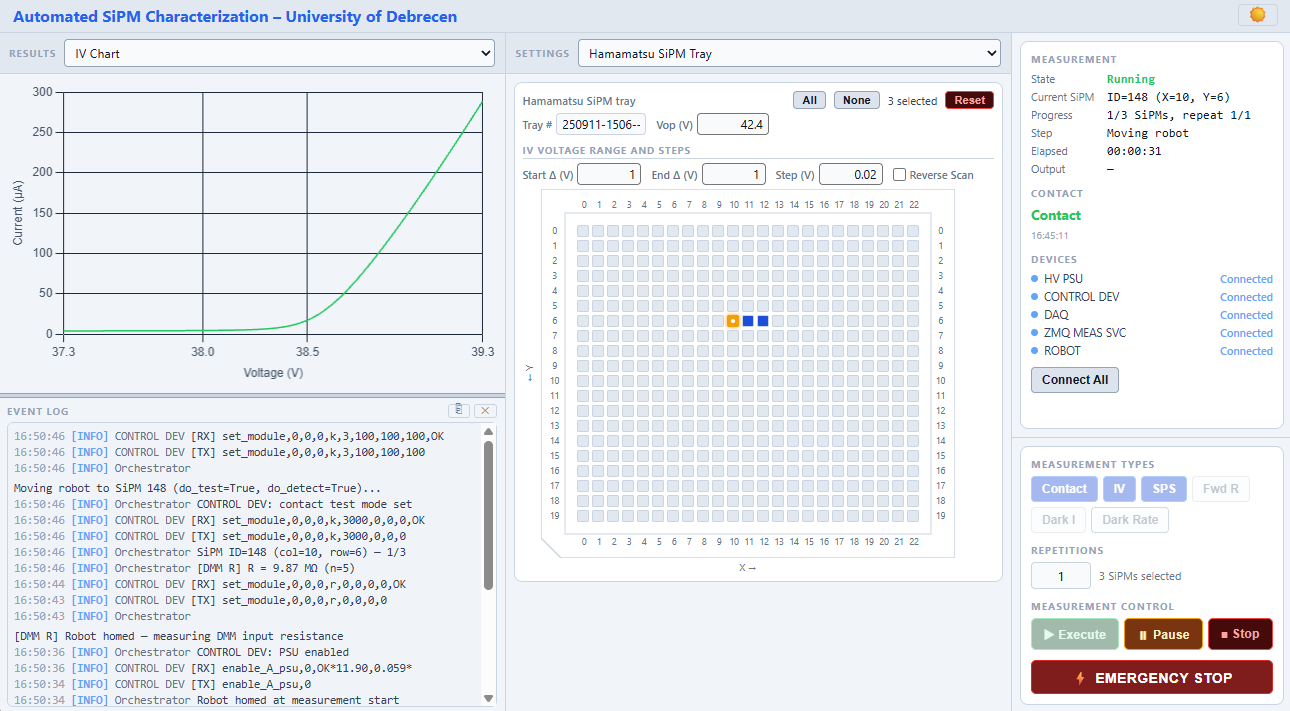}
    \caption{The web-based user interface, showing the tray map with the SiPM selection, the tray settings, the live IV curve and the measurement control buttons.}
    \label{fig:user_interface}
\end{figure*}

\subsubsection{User Interface}
\label{subsec:user_interface}
The operator interacts with the system through a web-based user interface, shown in Fig.~\ref{fig:user_interface}, which is hosted locally and can be accessed from the operator workstation on the local network. For each run the operator enters the tray identifier and the manufacturer-specified operating voltage \Vop\ of the tray, chooses the measurement types to be performed and the number of repetitions, and selects the SiPMs to be tested on a graphical map of the tray, either individually or the full tray at once. The operator can adjust the IV measurement parameters directly from the user interface, including the voltage window around the expected breakdown voltage, the voltage step size, and the optional reverse scan. After the operator presses \textit{Start}, the robot is homed, the instruments are enabled, and the sequence described in Sec.~\ref{subsec:measurement_sequence} runs through the selected SiPMs. During the run, the interface shows the status of the instruments, the tray map marks the device currently being measured as well as the previously completed and failed measurements, where failures are generally due to occasional poor contact. The IV curve and its derivative, as well as the SPS waveform oscilloscope, are displayed live for each device, and a log panel reports every step. The measurement can be paused, resumed or stopped at any time, and an emergency stop immediately aborts the sequence and switches off the bias voltage. Measurement settings that are intended to remain fixed between runs are stored in configuration files. These include the IV current limit and illumination intensity, as well as the SPS settings, namely the number and size of the voltage steps above breakdown, the number of recorded waveforms, and the pulser intensity. This approach ensures reproducible measurement conditions for all trays.

\subsubsection{Measurement Sequence}
\label{subsec:measurement_sequence}
A measurement run is started by the operator from the user interface, by selecting the tray, the SiPMs to be tested, the measurement types (IV, SPS) and the manufacturer-specified operating voltage \Vop\ of the tray. The orchestrator first checks that all required instruments are available, then processes the selected SiPMs one after another. For each SiPM, the control device is switched to contact-test mode, and the robot moves the probe head to it, refines its position with the camera and lowers the head until the contact detection circuit confirms the electrical connection; devices without valid contact are skipped and flagged. For the IV measurement, the control device routes the SiPM to the SMU and switches on the continuous illumination. An expected breakdown voltage is estimated from the user specified $\Vop \sim \Vbd + 4\, V$. The SMU sweeps the bias in a window around this estimate while the DMM records the voltage across the device. The breakdown voltage is determined online from the IV curve and serves as the reference for the subsequent SPS measurement. The HV PSU sets the bias in fixed steps above this value, and at each step the DMM measures the applied voltage, after which the control device enables the LED pulser and the digitizer records the triggered waveforms into a ROOT~\cite{ROOT:1997} file. The temperature is read before and after each measurement, and the robot lifts the probe head and continues to the next device until the tray is completed.

The raw data are then processed offline with a dedicated analysis framework based on ROOT, which fits the IV curves and single-photon spectra of each device and extracts the breakdown voltage as described in Sec.~\ref{sec:SiPM_Characterization_parameters}. The results are stored per SiPM, allowing comparison and quality assessment of a full production batch.

\section{SiPM Characterization Procedures} \label{sec:SiPM_Characterization_parameters}
\begin{figure}[ht!]
	\centering 
	\includegraphics[width=0.5\textwidth]{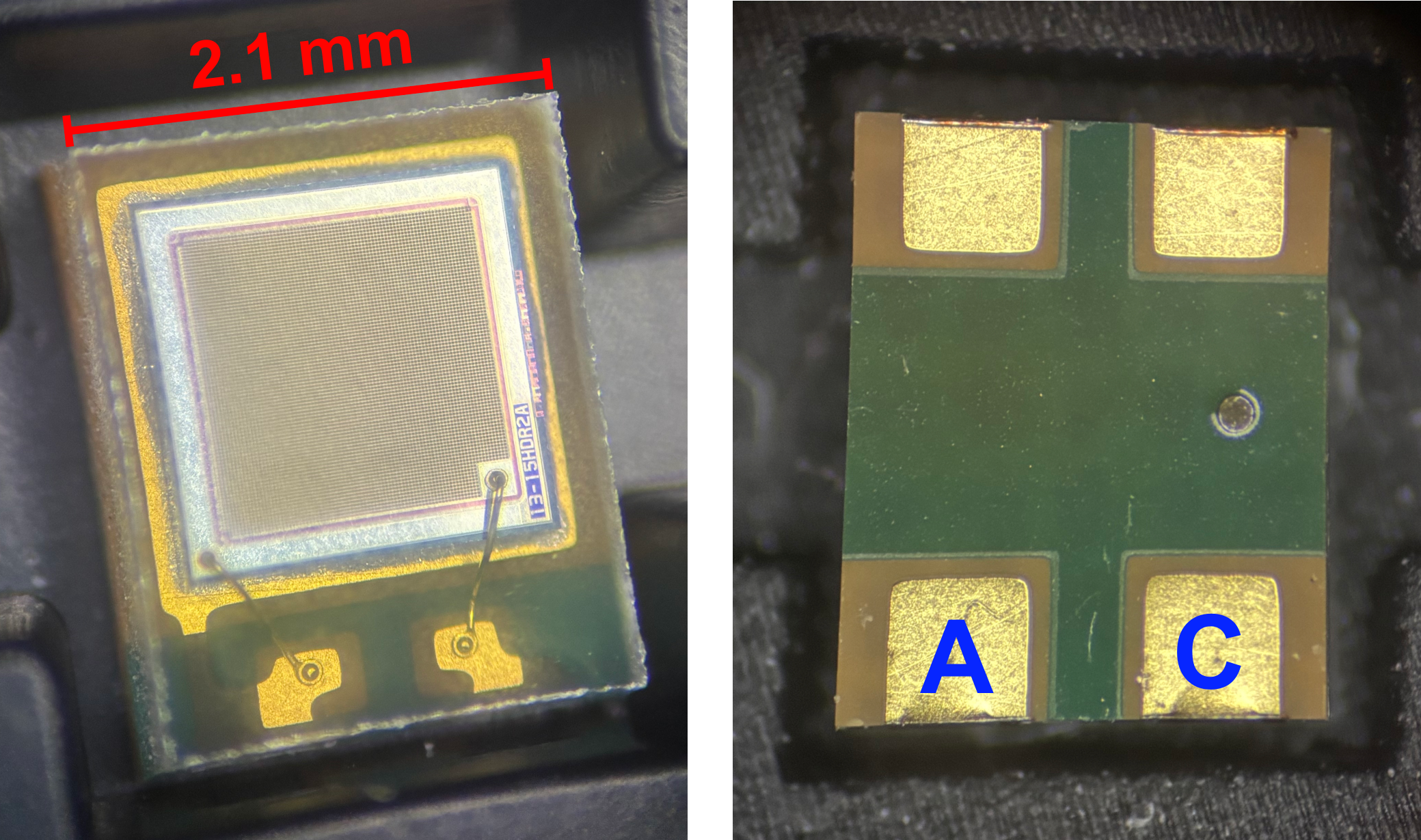}	
	\caption{A microscope image of the front (left) and back (right) of a single Hamamatsu \sipmmodel\ SiPM. The anode (A) and cathode (C) pads where the robot probe head connects are labeled on the right.} 
	\label{fig:sample_sipm_photo}
\end{figure}

The SiPMs employed for this study are model \sipmmodel\ SiPMs manufactured by Hamamatsu~\cite{S14160-1315PS}, with an active area of $1.3\times1.3$ mm$^2$. A total of \sipmnumber\ SiPMs were analyzed for this work, as part of the quality control campaign for the ePIC LFHCal. A microscope image of one \sipmmodel\ SiPM can be seen in Fig.~\ref{fig:sample_sipm_photo}. 

SiPMs can be characterized by several key parameters that summarize their operational behavior: most importantly the breakdown voltage \Vbd. The breakdown voltage is traditionally computed by a measurement of the single-photon spectrum over a range of voltages~\cite{Pagano2014:rad}, but can also be inferred from a simpler current-voltage scan~\cite{Hamamatsu:2022spec} which is much faster but differs from the more accurate SPS measurement by a roughly constant offset that varies between methods~\cite{Bonanno:2014tan,Hamamatsu:2022spec,Simonetta:2016gzu,Garutti:2014bya,Li2012:par, Dinu2017:par,Nagy:2016mfv}. For each SiPM, the IV curve is measured first to obtain an estimate of the breakdown voltage. This is then used to determine the voltage range for the SPS measurement. Since the SPS calculation is well-defined, it is discussed first below. We then describe and contrast the various methods of calculating breakdown voltage from the IV curve.

\subsection{SPS Breakdown Voltage}
\label{subsec:SPS_breakdown}

\begin{figure}[ht!]
    \centering
    \includegraphics[width=1\linewidth]{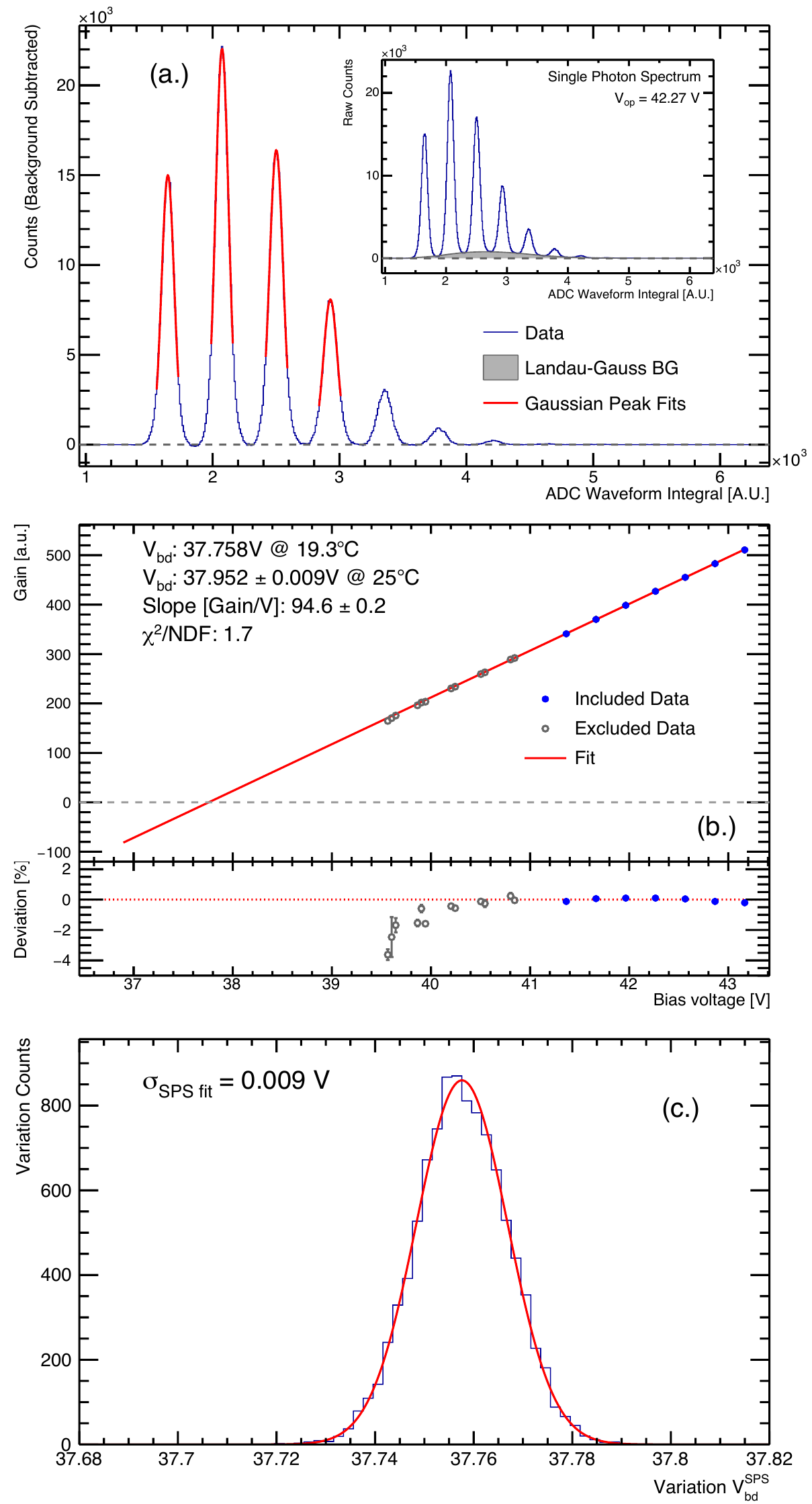}
    \caption{(a.) Sample SPS histogram before (inset) and after (main panel) Landau-Gauss background subtraction for a single SiPM at a single operating voltage. Discrete peaks for photon counts are clearly visible, with local Gaussian fits shown as red curves. The Gain is the average difference between fitted peaks. (b.) Extrapolation of the Gain vs. Operating Voltage to zero gain, which defines the SPS breakdown voltage. Measured gains used for extrapolation are shown in blue markers, and the corresponding linear fit is shown as a red line. Gray markers are sample data extracted at lower bias voltages, which are not included in the fitting. Uncertainties are smaller than the markers. The percentage deviation of each data point from the fit can be seen in the lower ratio panel. (c.) Distribution of Monte-Carlo variations of the breakdown voltage fitting, obtained by randomly shuffling data points in (b.) within uncertainties 10,000 times. The resulting histogram is fit to a normal distribution, shown as a red curve, to estimate the SPS measurement uncertainty.}
    \label{fig:SPS_breakdown_diagram}
\end{figure}

Silicon photomultipliers are capable of distinguishing discrete numbers of incoming photons under certain conditions, with the difference in integrated ADC waveform output between adjacent counts of photons called the gain, $G$. To measure the gain, the SiPMs are placed within the dark box and exposed to a controlled amount of light from an LED pulser, distributed uniformly by an optical-grade polymethyl methacrylate (PMMA) sheet. The SiPMs are then raised to sufficiently high operating voltage, around 4\,V above the nominal breakdown voltage reported by the manufacturer. A total of $10^6$ waveforms are recorded on the digitizer (Sec.~\ref{subsec:digitizer}) synchronized with the LED pulser, and the resulting waveforms are stored in a ROOT file for later analysis. The measurement is repeated 7 times in total over a range of operating voltages roughly in the range 4-6\,V above the breakdown. 

Later during the analysis stage the waveforms are integrated over the pulse range. The distribution of integrated ADC is well-modeled by a contribution from two sources: a Landau-Gauss background over which several discrete peaks sit. The Landau-Gauss base spectrum is fit to the local minima of the peaks, and subtracted from the distribution to estimate the contribution of the peaks alone. An example of this spectrum recorded for a real \sipmmodel\ SiPM, both before and after background subtraction, can be seen in Fig.~\ref{fig:SPS_breakdown_diagram} (a.). The background subtraction achieves a reasonable result, with valleys between peaks that are consistent with 0. Then, each of the first 4 peaks is fit to a Gaussian in a short range around the local maximum, and the mean of this fit is taken as the peak position. The average distance between subsequent fitted peaks is recorded as the gain for the given SiPM at the input operating voltage. This analysis is repeated for the remaining \Vop\ measurements, which are all taken at a range around 4-6\,V above the estimated breakdown (termed ``overvoltage''), where the peaks are most clearly visible and the background is subdominant. The resulting gains are plotted against \Vop; an example of this for a SiPM is shown in the blue markers of Fig.~\ref{fig:SPS_breakdown_diagram} (b.). These points are well described by a linear fit, which is then extrapolated to its $x$-intercept\textemdash the location where the gain between peaks is estimated to be zero\textemdash as the breakdown voltage \VbdSPS. Note that single photon spectra measured at voltages less than about 3\,V overvoltage contain larger background contributions, and discrete photon peaks begin to overlap. This causes the extracted gains to deviate from the linear trend, as can be seen in the gray markers of Fig.~\ref{fig:SPS_breakdown_diagram} (b.). All data shown in gray square markers contain at least 3 discernible peaks in the SPS. In this range, the peaks begin to merge and fitting becomes challenging, accompanied by an increase in uncertainty of at most 2\%. In cases where 3-4 peaks could be found, a small deviation ($\lesssim 5\%$) is observed. Therefore, we use 4-6\,V overvoltage, and always exactly the first 4 peaks, for fitting all SiPMs. 

To estimate the uncertainty on the extracted SPS breakdown voltage, we use a Monte Carlo procedure. Each of the 7 $(\Vop,G)$ points is assigned an uncertainty that corresponds to the standard deviation on the mean $\sigma / \sqrt{3}$ of the peak gain averaging. The $(\Vop,G)$ points are randomly adjusted according to a normal distribution with standard deviation aligned to this uncertainty, and the fit is repeated a total of 10,000 times under this adjustment. The resulting breakdown estimates form a normal distribution with mean aligning with the original \VbdSPS. The standard deviation of this distribution is taken as the uncertainty on \VbdSPS, which generally ranges from 7-15 mV. The resulting variation distribution from this procedure for the sample SiPM can be seen in panel (c.) of Fig.~\ref{fig:SPS_breakdown_diagram}.

\subsection{IV Breakdown Voltage}
\label{subsec:IV_breakdown_determination}

\begin{figure}[ht!]
    \centering
    \includegraphics[width=0.95\linewidth]{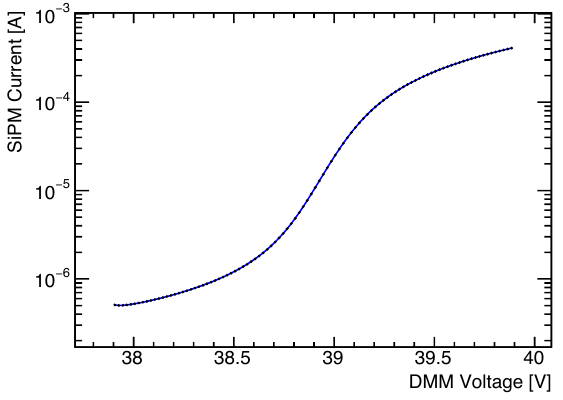}
    \caption{A sample current-voltage (IV) curve for a single SiPM over a $\pm 1$V range around its approximate breakdown voltage. Note the tested SiPM is the same as is shown in Fig.~\ref{fig:SPS_breakdown_diagram}.}
    \label{fig:IV_curve_example}
\end{figure}

The IV measurement is performed with a National Instruments PXIe chassis that houses a PXIe-8135 embedded controller, the PXIe-4136 SMU and the PXIe-4081 DMM (see Tab.~\ref{tab:tech_specs}). A dedicated NI service on the controller drives the instruments and communicates with the orchestrator through an API interface: the orchestrator sends the list of bias voltages and the current limit, polls the state of the measurement, and retrieves the measured data once the sweep is finished.

Before the sweep, the control device connects the SiPM to the SMU and the DMM and switches on the continuous LED illumination from the light channel assigned to the given tray position, with an intensity that can be set per SiPM. The voltage range is centered on an estimate of the breakdown voltage derived from the manufacturer-specified operating voltage, $V_{\rm bd}^{\rm est} = \Vop - 4\,{\rm V} + 34\,{\rm mV/^\circ C}\,(T - 25^\circ{\rm C})$, where $T$ is the temperature measured directly before the sweep. By default, the bias is stepped from 0.5~V below to 0.5~V above this estimate in 20~mV steps with a current limit of 1~mA; a reverse sweep can optionally be recorded as well. At each step, the SMU applies the voltage and measures the current, while the DMM measures the voltage directly across the SiPM, which is used as the voltage coordinate of the IV curve. Since the DMM is connected in parallel with the SiPM, a small part of the measured current flows through its input impedance. This input resistance is therefore measured at the beginning of each run, with the probe head parked away from the tray, and the corresponding current is subtracted from the SMU reading.

After the sweep, a first breakdown voltage is extracted online as the last peak of $\rmd \log I / \rmd V$, similar to the relative derivative method described below; 
it is displayed in the user interface and used to set the bias voltages of the subsequent SPS measurement. The IV points (DMM voltage, SMU current and SMU voltage) are written into a binary file per SiPM together with the tray and SiPM identifiers, the timestamp, the measured DMM input resistance and the temperatures recorded before and after the sweep. The final breakdown voltages are determined from these files in the offline analysis.\par

\begin{figure*}[ht!]
    \centering
    \includegraphics[width=\linewidth]{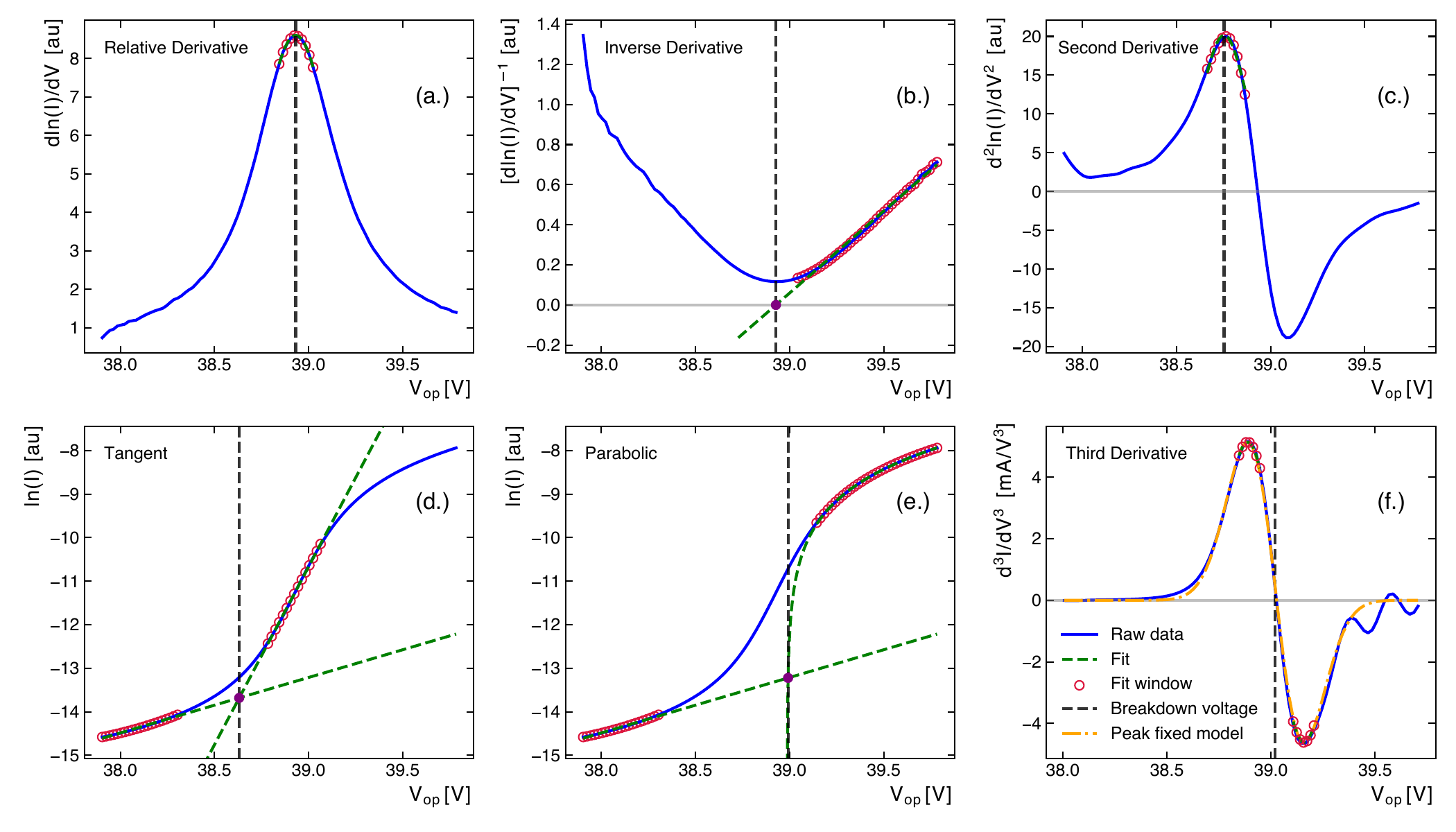}
    \caption{An illustration of six methods for determining the breakdown voltage \VbdIV\ of a SiPM, extracted from the sample SiPM IV curve shown in Fig.~\ref{fig:IV_curve_example}. In order, these are (a.) relative derivative (rd), (b.) inverse derivative (id), (c.) second derivative (2d), (d.) tangent (tan), (e.) parabolic (par) and (f.) third derivative. Note that obtained values differ despite being derived from the same IV curve.}
    \label{fig:IV_methods_illustration}
\end{figure*}

A variety of methods exist for estimating the breakdown voltage from the inflection point of the IV curve. A sample IV curve extracted for a \sipmmodel\ SiPM can be seen in Fig.~\ref{fig:IV_curve_example}. A list of published methods includes the extrapolation of a tangent line near the inflection point of the logarithm $\log(I)$, named the Tangent method, \VbdIVtanfit~\cite{Bonanno:2014tan}; finding the peak of the derivative of the logarithm $\rmd \log I / \rmd V$, called the Relative Derivative, \VbdIVrelder~\cite{Hamamatsu:2022spec}; finding the global maximum of the second derivative $\rmd^2 \log I / \rmd V^2$, labeled the Second Derivative, \VbdIVsecder~\cite{Simonetta:2016gzu}; extrapolating a linear fit of the asymptote in $1 / (\rmd \log I / \rmd V)$, called the Inverse Derivative, \VbdIVinvder~\cite{Garutti:2014bya}; a parabolic fit to the portion of the IV curve well above the breakdown voltage, labeled the Parabolic fit, \VbdIVparfit~\cite{Li2012:par, Dinu2017:par};  and a model fit to the third derivative, $\rmd^3 I / \rmd V^3$~\cite{Nagy:2016mfv}. For a diagrammatic illustration of these features for a measured SiPM IV curve, see Fig.~\ref{fig:IV_methods_illustration}. All of these methods are generally heuristic, and motivated by a variety of underlying physical principles. Access to a large dataset of SiPMs presents an opportunity to compare these methods in detail, and understand if a best choice is clear from the data. Our implementations of these methods are detailed in the following procedures.

\begin{itemize}
    \item \textit{Relative derivative} (\VbdIVrelder). The breakdown is estimated as the global maximum of $\rmd \log I / \rmd V$, computed using a finite difference approximation~\cite{Fornberg:1988} from sampled IV data, implemented in Python's \textsc{NumPy} package~\cite{harris:2020} as \texttt{numpy.gradient()}. The largest approximated array value is chosen as an initial guess $V_0$, and a window $[V_0 - 0.1V,\, V_0 + 0.1V]$ is used to fit a Gaussian curve. The mean/peak of this distribution is taken as \VbdIVrelder. 

    \item \textit{Inverse derivative} (\VbdIVinvder). The curve $\rmd \log I / \rmd V$ is estimated numerically as for the relative derivative, and then the reciprocal curve $1 / (\rmd \log I / \rmd V)$ is computed. A degree-1 polynomial is fit against the reciprocal curve in the domain $[\VbdIVrelder + 0.10V,\, V_{\rm max}]$, where $V_{\rm max}$ is the largest measured voltage. The fitting procedure is polynomial least squares fitting via \texttt{numpy.polyfit()}. The $x$-intercept of this fit line gives \VbdIVinvder. 

    \item \textit{Second Derivative} (\VbdIVsecder). The second derivative of the logarithm $\rmd^2 \log I / \rmd V^2$ is estimated using two applications of \texttt{numpy.gradient()}. After each derivative estimate, a Savitzky-Golay (SG) filter~\cite{Savitzky:1964} with polynomial order 3 and convolution window size 11 is applied to the data points to smooth numerical noise without affecting the local distributional average. Then the global maximum is estimated as for the relative derivative; the highest data point in the second derivative estimate gives an estimate $V_0$ and a Gaussian is fit in a $V_0 \pm 0.1$V window. The mean/peak of the fit curve provides the estimate \VbdIVsecder.

    \item \textit{Tangent} (\VbdIVtanfit). Rather than estimate derivatives, two lines are fit using \texttt{numpy.polyfit()} within two different regimes of the measured IV curve. One line is fit to the ``baseline'' region, estimated as $[V_{\rm min}, \VbdIVrelder - 0.6V]$, with $V_{\rm min}$ the lowest available data point. The second ``inflection'' line is fit in the range $\VbdIVrelder \pm 0.15V$. The intersection of these two lines makes \VbdIVtanfit. 

    \item \textit{Parabolic} (\VbdIVparfit). The baseline first-degree polynomial fitting is done exactly as for the tangent method. Then, a second order polynomial is fit within the upper region of the voltage curve, $[\VbdIVrelder + 0.20, V_{\rm max}]$. The parabola fitting is also performed by least squares using \texttt{numpy.polyfit()}. Note that the fitting is performed against the IV curve, not the logarithm curve $\log(I(V))$. The intersection of the baseline and polynomial is estimated using the root finding procedure described in~\cite{Brent:1973}, implemented in \textsc{SciPy}~\cite{SciPy:2020} as \texttt{scipy.optimize.brentq()}, which gives the estimate \VbdIVparfit.

    \item \textit{Third Derivative} (\VbdIVthrder). The third derivative of the IV curve $\rmd^3 I / \rmd V^3$ is estimated using a 3rd differentiating SG filter, with polynomial order 3 and window size 11, to avoid propagation of numerical noise in a finite difference method. Then, following the procedures described in Ref.~\cite{Nagy:2016mfv}, the curve is smoothed with a smoothing SG filter of the same window size and polynomial order as the differentiating filter, though it was found that this step was not strictly necessary and has a small effect on the results. In Ref.~\cite{Nagy:2016mfv}, the 3rd derivative curve is fit against the functional form
    \begin{equation}\label{eq:third_deriv_function}
        \frac{\rmd^3I}{\rmd V^3} = A\left(2 - \frac{h}{\sigma^2} \left(V - V_{01}\right)\right) \exp \left[- \frac{(V - V_{01})^2}{2\sigma^2} \right],
    \end{equation}
    and the estimate of the breakdown voltage is either the ``turn-on voltage'' $V_{01}$ or the ``turn-off voltage'' $V_{10} = V_{01} - h$, evaluated using the fit parameters $\{A, V_{01}, \sigma, h\}$ extracted from the fit. However, for all \sipmmodel\ SiPMs studied, we could find no fitting algorithm that reliably extracted fit parameters. An explanation for this phenomenon as it connects to SiPM properties is included in~\ref{appendix:third_derivative}. 
    
    The third derivative contains two characteristic peaks, one with $\rmd^3 I / \rmd V^3$ above zero and the other below. We obtain these peaks by fitting a Gaussian in a neighborhood around each one as for the other methods, and label them by their $(V, \rmd^3 I / \rmd V^3)$ coordinates as $(V_+, h_+)$ for the positive peak and $(V_-, h_-)$ for the negative. Then, we constrain the model of Eqn.~\ref{eq:third_deriv_function} to pass through both points. This amounts to four independent equations in the four unknowns $\{A, V_{01}, \sigma, h\}$, which can be inverted explicitly to extract the breakdown estimates $V_{01}$ and $V_{10}$. This requires the numerical inversion of one implicit equation to obtain the nondimensionalized parameter $z = \sigma / h$, which is performed using the root finder~\cite{Brent:1973} implemented in ROOT as \texttt{ROOT::Math::BrentRootFinder}. The remaining parameters are then given analytically from $z,\, V_{\pm}, \, h_{\pm}$.
    
    This procedure provides consistent, deterministic and reasonable fits, as can be seen for an example SiPM in Fig.~\ref{fig:IV_methods_illustration}. In the full \sipmnumber\ SiPM dataset, this method fails to extract parameters in only 43 IV curves, a failure rate of 0.26\%. However, we find that there is still significant variation in the extracted value of $h$, which is explored in~\ref{appendix:third_derivative}. Therefore we consider only $V_{10}$ here, and additionally label this value \VbdIVthrder.
    
\end{itemize}
Note that the result of the relative derivative method \VbdIVrelder\ is used as a reference point for the tangent fit. The systematic uncertainty due to the choice of fit ranges and parameters is described in detail in Sec.~\ref{sec:systematics}.

\begin{figure*}[ht!]
    \centering
    \includegraphics[width=\linewidth]{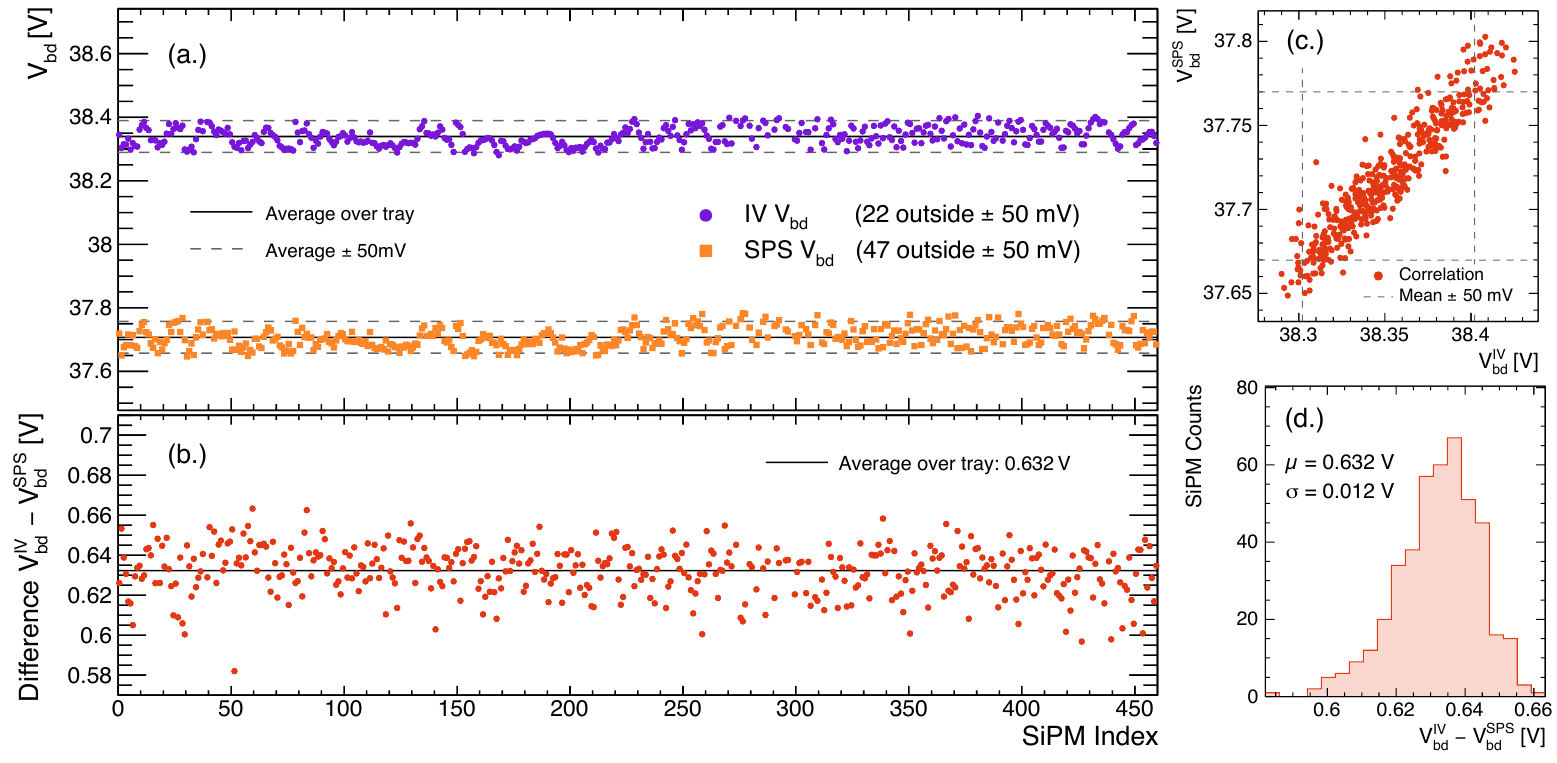}
    \caption{(a.) Comparison between breakdown voltage measurements from SPS extrapolation (orange square markers) and IV relative derivative extraction (purple circle markers) for 460 SiPMs in a single tray. (b.) Difference of IV - SPS breakdown voltage, shown across SiPM index. A line is drawn to show the average difference. (c.) Correlation scatter plot of IV and SPS breakdown values. (d.) Histogram of projected difference between IV and SPS methods for this tray. The mean and standard deviation of the residual distribution are also shown.}
    \label{fig:IV_SPS_comparison}
\end{figure*}

Each method differs from the SPS breakdown voltage \VbdSPS\ by a different offset, as can be seen in Fig.~\ref{fig:IV_methods_illustration}. This makes a clear choice between these methods for estimation of \Vbd\ difficult. The availability of a large sample of SiPMs therefore motivates a high-statistics study of these methods to understand which, if any, is preferred by data for predicting the SPS breakdown voltage. In this, two parameters are of interest: the mean $\mu_r$ and standard deviation $\sigma_r$ of the distributions of residuals $\VbdIV - \VbdSPS$ for each method. A favorable IV method may agree either in value with the SPS ($\mu_r \sim 0$) or offer a precise determination of the breakdown ($\sigma_r \sim 0$) regardless of the mean offset; either of these may be more strongly preferred depending on the application. Note that because the IV and SPS determinations are statistically independent, we expect $\sigma_r^2 = \sigma_{\rm SPS}^2 + \sigma_{\rm IV}^2$ and therefore $\sigma_r$ is bounded below by the uncertainty on the SPS determination $\sigma_{\rm SPS}$.

\subsection{Comparison of SPS and IV Methods}

For the majority of the data analyzed, the relative derivative method is used as the nominal approach for determining \Vbd\ from the IV curve, and is determined for every SiPM in addition to the SPS breakdown. The relative derivative extraction was found to be offset from the \VbdSPS\ by approximately $0.5$ V for \sipmmodel\ SiPMs, but remains well-correlated with SPS results. The IV and SPS extractions are shown for a single tray of 460 SiPMs in Fig.~\ref{fig:IV_SPS_comparison}. In particular, the spread of residuals $\VbdIV - \VbdSPS$ is much more tightly constrained than the spread of SiPM breakdown voltages across the tray. 

It is worth noting that the dependence of \Vbd\ on the SiPM index/location in the tray exhibits some apparent local correlations, as can be seen most prominently for the displayed tray in Fig.~\ref{fig:IV_SPS_comparison} within the region of SiPM index from 0 to 250. All trays studied exhibited some form of these local features, though no two trays exhibit the same correlations within the same regions. No common pattern emerged among the tested 37 trays. In addition, when the SiPMs are scrambled randomly within the tray, the correlations vanish, indicating they are not a systematic effect of the setup itself. We suspect these local fluctuations are an artifact of the manufacturing process, where SiPMs created at similar times/conditions exhibit more closely comparable behaviors. 

Lastly, as can be seen in the example tray depicted in Fig.~\ref{fig:IV_SPS_comparison}, there is a somewhat high rate  ($\gtrsim$10\%) of observed SiPM breakdown voltage outside of a $\pm 50$ mV window of the tray average. However, this is at least partly due to statistical and systematic uncertainties. Both the measurement device and the analysis procedure introduce small systematic uncertainties, which are convoluted with the true distribution of SiPM characteristics to yield longer tails than are actually present in that distribution. Therefore, we study and quantify these systematic contributions in an effort to estimate features of the true underlying distribution.

\section{Systematics of the Setup} \label{sec:systematics}

To extract the best estimates of SiPM characteristics, systematic effects of the setup or of the SiPMs themselves should be understood and corrected for. This generally begins with temperature correction, as the SiPM breakdown voltage changes approximately linearly with temperature over a wide range~\cite{Iwai:2019, Biroth:2015, Lightfoot:2008, Anfimov:2021}. Hamamatsu provides a specified temperature correction coefficient of 34 mV/$^\circ$C for the breakdown voltage, valid over a wide range of device operating temperatures~\cite{Hamamatsu:2022spec}. All breakdown voltage estimates are corrected to a nominal 25$^\circ$C using this coefficient.

\begin{figure}[ht!]
    \centering
    \includegraphics[width=0.9\linewidth]{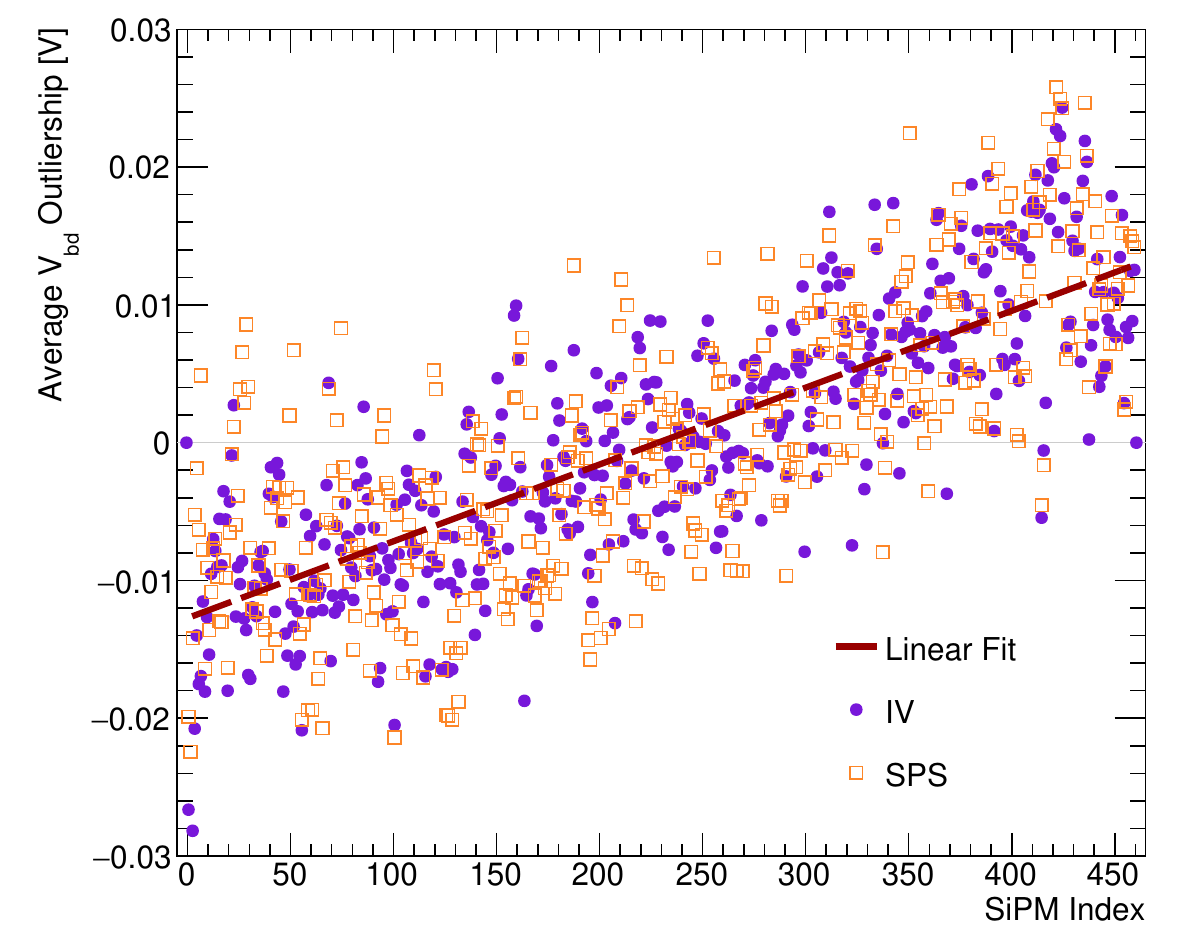}
    \caption{Average outliership (difference from tray average) in each SiPM test position, averaged over all 37 trays. Both SPS and IV data are fit to a common line, shown in red.}
    \label{fig:outliership_temperature_gradient}
\end{figure}

After this correction, a correlation was revealed between the deviation of a given SiPM's breakdown voltage from the measured tray average (labeled ``outliership'') and its position in the measuring tray, see Fig.~\ref{fig:outliership_temperature_gradient}. SiPMs measured in reverse order showed the opposite trend. This indicates that the correlation comes from a small additional temperature gradient that develops across the tray during the measurement, which the temperature sensors at the sides of the tray do not capture (see Sec.~\ref{subsec:dark_box}). A linear fit to the SPS and IV outliership data in Fig.~\ref{fig:outliership_temperature_gradient} determined a position-dependent correction 
which amounts to a 24 mV difference across the 460 SiPMs. This correction is applied to all measured \Vbd\ data. We keep the first measurement (index 0) unchanged, where the data are unaffected by the temperature rise.

To get a sense for the systematic effects of the setup itself, we repeated measurements for two trays (920 total SiPMs) five times each and recorded the residuals of each repetition's extracted \Vbd\ against the corresponding mean among the 5 tests for the same SiPM. These distributions are summed to get an estimate for the reproducibility uncertainty as the standard deviation $\sigma_{\rm reprod}$. In addition, the skewness $S_{\rm reprod}$ is recorded; we note that it fluctuates between methods, as can be seen in Tab.~\ref{tab:reproducibility_moments}.

\begin{table}[ht]
    \centering
     \fontsize{9.5pt}{13pt}\selectfont
    \begin{tabular}{c|cc}
        Method & $\sigma_{\rm reprod}$ [mV] & $S_{\rm reprod}$   \\
        \hline
        \VbdSPS & 12 & 0.07  \\
        \VbdIVrelder & 1.8 & -0.46 \\
        \VbdIVinvder & 2.8 & -0.18 \\
        \VbdIVsecder & 2.6 & -0.08 \\
        \VbdIVtanfit & 1.7 & -0.46 \\
        \VbdIVparfit &  2.1 & -0.32 \\
        \VbdIVthrder &  6.1 &  0.54 \\
    \end{tabular}
    \caption{Standard deviation and skewness of the reproducibility distributions for the different methods in 5 repeated tests for 2 trays of SiPMs.}
    \label{tab:reproducibility_moments}
\end{table}
The standard deviation $\sigma_{\rm reprod}$ of these distributions is taken as a systematic uncertainty on the extractions of \Vbd. As an additional check on the location dependence of test results, some trays of SiPMs were tested, scrambled so as to randomize the test locations of each SiPM, and re-tested multiple times. The results in each of these scrambled position tests produced distributions of residuals consistent with the reproducibility results shown in Tab.~\ref{tab:reproducibility_moments}, and so no additional uncertainty for the SiPM position is attributed. These results provide our estimate of the systematic uncertainty attributed to the measurement apparatus.

\begin{table*}[ht!]
    \centering
      \fontsize{9.5pt}{13pt}\selectfont
    \begin{tabular}{c|l|ccc|cc}
        Method & Setting & Nominal & Var. $-$ & Var. $+$ & \makecell{Syst. on Mean\\$M_r$ [mV]} & \makecell{Syst. on Std. Dev\\$\sigma_r$ [mV]} \\
        
        \hline
        \multirow{2}{*}{\makecell{Relative Derivative\\ \VbdIVrelder}} & Gaussian Fit Window [mV] & $\pm 100$ & $\pm 50$ & $\pm 150$ & 7.8 & 0.07 \\
        & Temperature Coefficient [mV/$^{\circ}$C] & 34 & 32 & 36 & - & - \\
        \hline
        & \multicolumn{4}{r|}{Total} & 7.8 & 0.07\\

        \hline
        \multirow{3}{*}{\makecell{Inverse Derivative\\ \VbdIVinvder}} & Linear Fit Min. Above \VbdIVrelder [mV] & 100 & 50 & 150 & 18 & 0.05 \\
        & Linear Fit Max. Below $V_{\rm max}$ [mV] & 0 & 100 & 0 & 9.0 & 0.03 \\
        & Temperature Coefficient [mV/$^{\circ}$C] & 34 & 32 & 36 & - & - \\
        \hline
        & \multicolumn{4}{r|}{Total} & 20 & 0.06 \\

        \hline
        \multirow{4}{*}{\makecell{Second Derivative\\ \VbdIVsecder}} & Gaussian Fit Window [mV] & $\pm 100$ & $\pm 50$ & $\pm 150$ & 22 & 0.04 \\
        & SG Smoothing Filter Poly. Order & 2 or 3 & - & 4 or 5 & 1.2 & 0.04 \\
        & SG Filter Window Size & 11 & - & 13 & 1.2 & 0.03 \\
        & Temperature Coefficient [mV/$^{\circ}$C] & 34 & 32 & 36 & - & - \\
        \hline
        & \multicolumn{4}{r|}{Total} & 22 & 0.06 \\

        \hline
        \multirow{4}{*}{\makecell{Tangent Fit\\ \VbdIVtanfit}} & Baseline Min. Above $V_{\rm min}$ [mV] & 0 & - & 50 & 5.7 & 0.05 \\
        & Baseline Max. Below \VbdIVrelder [mV] & 600 & 550 & 650 & 12 & 0.06 \\
        & Inflection Fit Around \VbdIVrelder [mV] & $\pm 150$ & $\pm 100$ & $\pm 200$ & 13 & 0.03 \\
        & Temperature Coefficient [mV/$^{\circ}$C] & 34 & 32 & 36 & - & - \\
        \hline
        & \multicolumn{4}{r|}{Total} & 18 & 0.09 \\

        \hline
        \multirow{4}{*}{\makecell{Parabolic Fit\\ \VbdIVparfit}} & Baseline Min. Above $V_{\rm min}$ [mV] & 0 & 50 & - & 0.36 & 0.01 \\
        &Baseline Max. Below \VbdIVrelder [mV] & 600 & 550 & 650 & 0.33 & 0.01 \\
        &Parabola Min. Above \VbdIVrelder [mV] & 200 & 150 & 250 & 11  & 0.25 \\
        &Temperature Coefficient [mV/$^{\circ}$C] & 34 & 32 & 36 & - & - \\
        \hline
        &\multicolumn{4}{r|}{Total} & 11 & 0.25 \\

        \hline
        \multirow{5}{*}{\makecell{Third Derivative\\ \VbdIVthrder}} & Gaussian Fit Window [mV] & $\pm 60$ & $\pm 40$ & $\pm 100$ & 1.1 & 0.18 \\
        & SG Smooth/Diff. Filter Poly. Order & 3 & - & 4 & 0.72 & 2.3 \\
        & Number of Applied Smooths to $\rmd^3 I / \rmd V^3$ & 3 & 0 & 5 & 1.0 & 1.7 \\
        & SG Filter Window Size & 11 & 9 & 13 & 1.6 & 2.4 \\
        & Temperature Coefficient [mV/$^{\circ}$C] & 34 & 32 & 36 & - & - \\
        \hline
        & \multicolumn{4}{r|}{Total} & 2.3 & 3.8 \\

    \end{tabular}
    \caption{Summary of the systematic variations and resulting systematic uncertainties on the mean $M_r$ and standard deviation $\sigma_r$ of residual distributions (IV - SPS) for each of the various IV-curve based determinations of \Vbd.}
    \label{tab:systematics}
\end{table*}

In addition, several of the methods require definitions of certain parameters at the data analysis stage, such as limits of fit regions, or applications of a Savitzky-Golay filter~\cite{Savitzky:1964} to smooth numerical noise during differentiation. Through multiple iterations and a scan across the parameter space, the final parameters were chosen so as to minimize the standard deviation of residuals \VbdIV\ - \VbdSPS\ across all SiPMs, except in cases where this led to non-physical artifacts. Specifically, the lower range for the parabolic fit in \VbdIVparfit\ was chosen so as to improve the fit $\chi^2$, though this results in a slightly larger final residual standard deviation. We found that when the fit included points near the inflection region, these points skew the fit, resulting in a discretization of the extracted \VbdIVparfit. Systematic uncertainties for each choice of parameters are estimated by performing variations above and/or below the nominal, and re-running the full analysis procedure. The change in the mean $M_r$ and standard deviation $\sigma_r$ are tabulated as systematic uncertainties in Tab.~\ref{tab:systematics}. The full systematic uncertainty for each method is the quadrature sum of each contribution. 

Lastly, it's worth noting that a small fraction of measured SiPMs failed to be processed. This may occur either because a SiPM was jostled during testing and failed to make electrical connection with the tester probe, or because it failed to meet requirements of the analysis scripts. A total of 85/\sipmnumber\ SiPMs failed to make connection, a failure rate of 0.51\%. In addition, 12 SiPMs failed in processing for any of the first 5 IV methods discussed in Sec.~\ref{subsec:IV_breakdown_determination}, and were excluded from calculation in all methods. A larger total count of 43 SiPMs failed in extraction of \VbdIVthrder, but this is due to a feature of the third derivative method discussed in~\ref{appendix:third_derivative}, and so these SiPMs are not excluded from calculations of the other IV methods.

\section{Breakdown Voltage Results and Method Comparison} \label{sec:results}
\begin{figure}[ht!]
    \centering
    \includegraphics[width=0.9\linewidth]{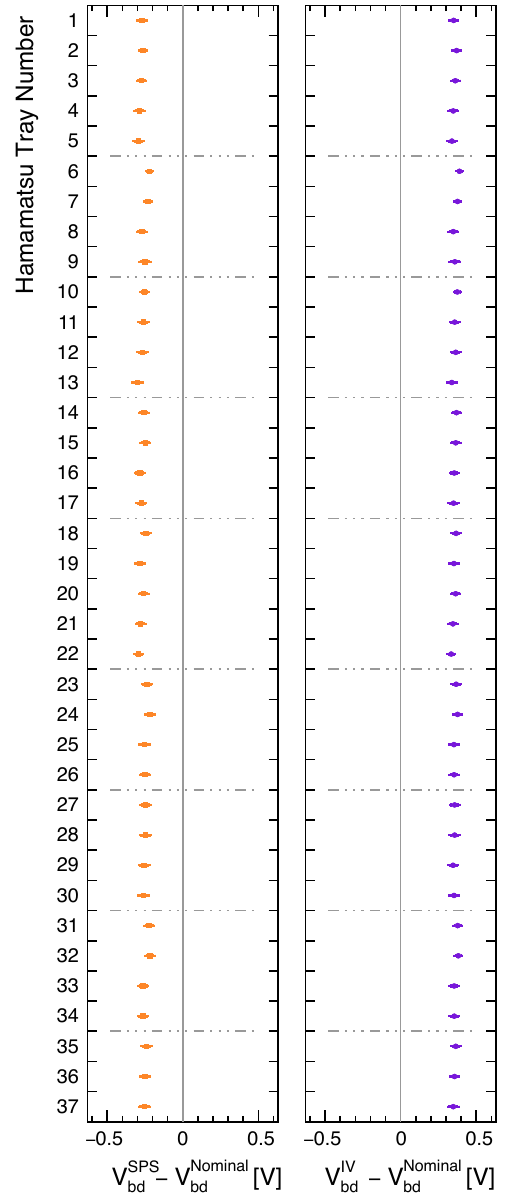}
    \caption{Results of the mean measured \VbdIVrelder\ (purple circles) and \VbdSPS\ (orange squares) across all measured trays, relative to the nominal values reported by Hamamatsu. Dot-dashed lines delineate received batches of SiPMs. Uncertainties are the standard deviation of the breakdown voltage within the tray.}
    \label{fig:results_alltrays}
\end{figure}

\begin{figure*}[ht!]
    \centering
    \includegraphics[width=1.00\linewidth]{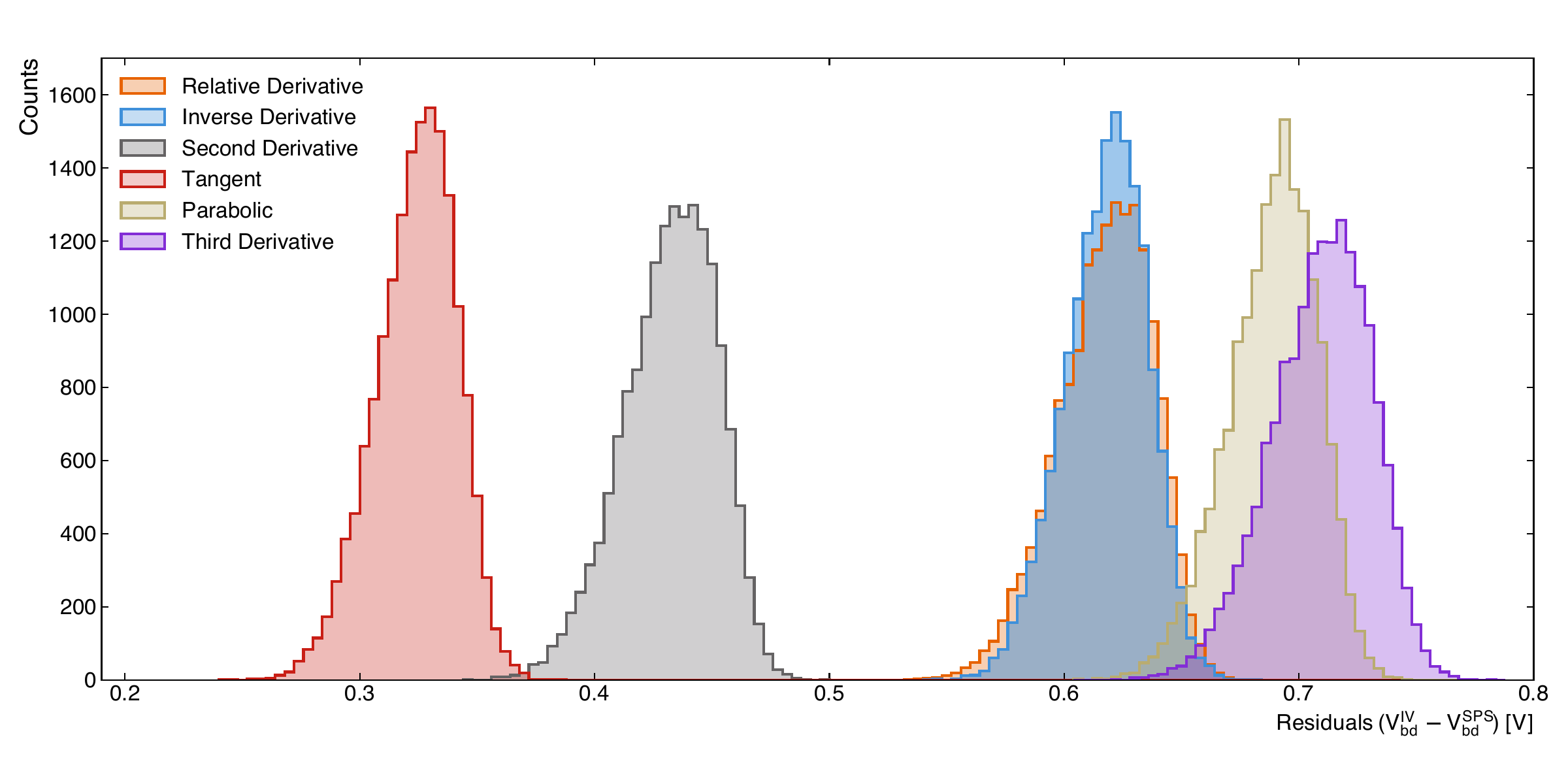}
    \caption{Histogram of the differences between \VbdSPS\ and  the various \VbdIV\ methods for each SiPM across the dataset, including 16,523 SiPMs for the first 5 methods and 16,492 SiPMs for \VbdIVthrder.}
    \label{fig:results_IV_methods_comparison}
\end{figure*}

The resulting measurements for each tray analyzed in the QC sample for both IV and SPS \Vbd\ can be seen in Fig.~\ref{fig:results_alltrays}; the values reported by the manufacturer for each tray are labeled ``nominal,'' shown in the gray line. Note that each data point represents about $N_{\rm SiPM} = 460$ SiPMs, with the exception of the final tray which instead has 60. Uncertainties shown are the standard deviation $\sigma_{\rm tray}$ of the given tray. All values are temperature-corrected to $25^{\circ}$C. The resulting values for \VbdIVrelder, \VbdSPS, and Hamamatsu's reported \Vbd\ are all consistent with a uniform nonzero offset, as can be seen in Fig.~\ref{fig:results_alltrays}. On average, our measured SPS breakdown voltage is $0.257 \pm 0.003$ V lower than Hamamatsu's reported values, and \VbdIVrelder\ is $0.359 \pm 0.002$ V above the nominal.

In addition, we compare the six methods for computing \VbdIV\ discussed in Sec.~\ref{subsec:IV_breakdown_determination}. For each SiPM and method, residuals are computed by subtracting \VbdSPS\ from \VbdIV\ after correction to $25^{\circ}$C, and gathered into histograms displayed in Fig.~\ref{fig:results_IV_methods_comparison}. The six IV methods are all well-correlated with \VbdSPS, producing tightly constrained residual histograms with standard deviations that vary by just a few mV between methods. No method is vastly preferable to the others in terms of residual spread, indicating that all of the methods under study perform reasonably in estimating the SiPM breakdown voltage from different features of the IV curve. The offset $M_r$ relative to the SPS, however, varies greatly between methods. This may be a parameter of interest if the IV breakdown measurement is desired as a proxy for \VbdSPS, in which case the tangent method \VbdIVtanfit\ has the smallest offset relative to \VbdSPS\ for \sipmmodel\ SiPMs, followed by \VbdIVsecder. On the other hand, the clustering of \VbdIVrelder\,, \VbdIVinvder\,, \VbdIVparfit\,and \VbdIVthrder\ around 0.6 V - 0.7 V suggests that these methods are narrowing in on a similar feature of the IV curve through varying approaches. This may be consistent with the turn-on/turn-off hysteresis picture discussed in Ref.~\cite{Nagy:2016mfv}, where the ordering of $M_r$ among methods relative to \VbdSPS\ in the larger MPPC S12572-015P SiPMs agrees with the values presented in Tab.~\ref{tab:distrubition_moments}. 

To get a clearer sense of how the methods compare, we show in  Tab.~\ref{tab:distrubition_moments} for each method  the statistical moments of $\VbdIV - \VbdSPS$, the residual distributions for all measured SiPMs. The statistical significance of each moment was estimated\footnote{ $\delta M_r = \sigma_r / \sqrt{N_{\rm SiPM}}$ on the mean, $\delta \sigma_r = \sigma_r / \sqrt{2 (N_{\rm SiPM} - 1)}$ on the standard deviation, and $\delta S_r \approx \sqrt{6 / N}$ on the skewness. } and upper bounds of $\delta M_r \le 1.6 \, \mu V$, $\delta \sigma_r \le 1.2 \, \mu V$, $\delta S_r \le 0.019$ are determined, revealing that the observed skewness is a more than 15$\sigma$ effect. Further study is needed to determine the cause of this small but significant skewness. 

\begin{table}[ht!]
    \centering
    \fontsize{9.5pt}{13pt}\selectfont
    \begin{tabular}{c|ccc}
        \hline
        Method & $M_r$ [V] & $\sigma_r = \sqrt{\mu_2}$ [V] & $S_r = \mu_3/\sigma^3$ \\
        \hline 
        \VbdIVrelder & 0.617 & 0.020 & -0.436 \\
        \VbdIVinvder & 0.617 & 0.017 & -0.303 \\
        \VbdIVsecder & 0.432 & 0.020 & -0.424 \\
        \VbdIVtanfit & 0.324 & 0.017 & -0.399 \\
        \VbdIVparfit & 0.689 & 0.019 & -0.433 \\
        \VbdIVthrder & 0.709 & 0.021 & -0.381 \\
        \hline

    \end{tabular}
    \caption{Statistical moments of the residual distributions shown in Fig.~\ref{fig:results_IV_methods_comparison}.}
    \label{tab:distrubition_moments}
\end{table}

We can also interpret the spread of residuals in Fig.~\ref{fig:results_IV_methods_comparison} relative to the inherent uncertainty on the SPS measurement, as an approximation of the inherent measurement uncertainty of each IV method itself. The reproducibility study summarized in Tab.~\ref{tab:reproducibility_moments} indicates a measurement uncertainty on \VbdSPS\ of around 12 mV, so the distributions shown in Fig.~\ref{fig:results_IV_methods_comparison} should have a standard deviation $\sigma_r$ bounded below by 12 mV. Indeed, the smallest observed standard deviation is $\sigma_r = 17$ mV for both the tangent method \VbdIVtanfit\ and inverse derivative \VbdIVinvder.

\section{Automated Optical Inspection of SiPM Active Surfaces} 
\label{sec:opticalscan}
\begin{figure}[ht!]
    \centering
    \includegraphics[width=0.90\linewidth]{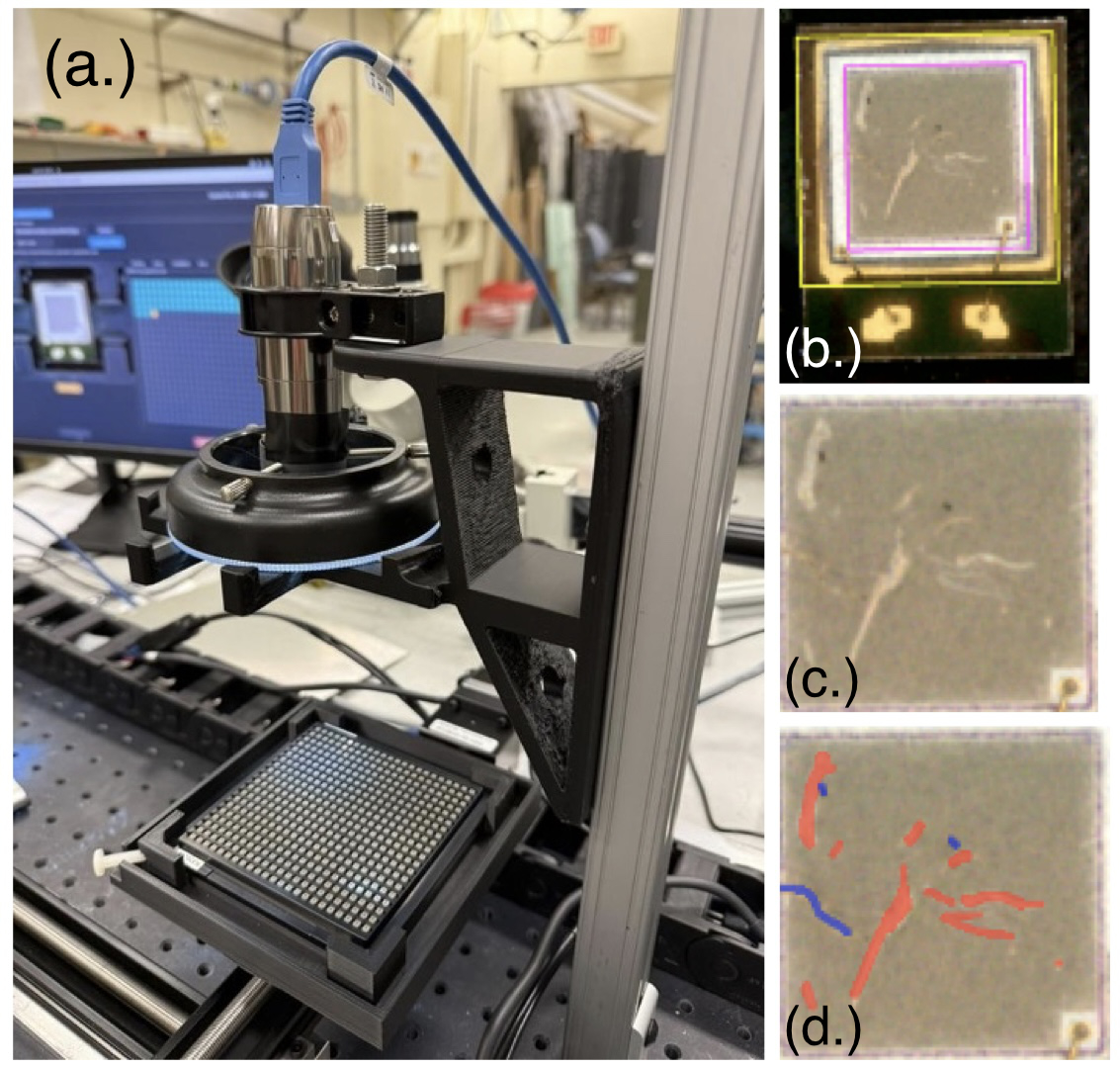}
    \caption{(a.) Automated optical inspection setup. (b.--d.) CNN-based analysis workflow:
    (b.) image of a single SiPM with surface imperfections, where the magenta box marks
    the active area used for analysis; (c.) the cropped active area; (d.) CNN segmentation
    of (c.), with surface imperfections (scratches and epoxy bubbles) in red and
    debris in blue.}
    \label{fig:optical_scan}
\end{figure}

Physical imperfections on the SiPM surface, such as scratches or bubbles in the epoxy window, as well as foreign debris can affect light collection and must therefore be monitored during quality control. To characterize these imperfections across a large quantity of SiPMs, we built an automated optical inspection system that pairs a fixed digital microscope camera with Velmex translation stages. These stages raster-scan each SiPM tray in the x–y plane so that every SiPM passes under the camera in sequence without manual repositioning (Fig.~\ref{fig:optical_scan}(a.)). A full tray is imaged in about 40 minutes, and the resulting images are cropped to individual SiPMs (Fig.~\ref{fig:optical_scan}(b.)) and then to their active area (Fig.~\ref{fig:optical_scan}(c.)).

The cropped images are analyzed with a convolutional neural network (CNN) for semantic segmentation, which assigns each pixel to one of three classes: clean surface, surface imperfections (scratches and epoxy bubbles), or foreign debris. The training set was taken from three trays with known handling damage, chosen so that it contains a large number of imperfect SiPMs. The images were labeled by hand with colored masks: 332 of these 1,380 SiPMs showed surface imperfections, covering up to 22.3\% of the active area of a single SiPM, while the rest were pristine. These labeled images were used to train a U-Net segmentation model~\cite{Ronneberger:2015unet} with a ResNet-34 encoder~\cite{He:2016resnet}, initialized with ImageNet weights~\cite{Deng:2009imagenet} and trained with a combined Dice~\cite{Milletari:2016vnet} and Focal loss~\cite{Lin:2017focal} using the Adam optimizer~\cite{Kingma:2014adam}, a learning rate of $10^{-4}$, a batch size of 8, and 15 epochs. Data augmentation by flips, small rotations, shifts, and scaling was applied. Training of the model takes about 12 minutes on a Google Colab T4 GPU, and inference roughly 3 minutes per tray on an Apple M1 Pro CPU. An example of the CNN output is shown in Fig.~\ref{fig:optical_scan}(d.): pixels classified as surface imperfections are shown in red and debris in blue, and the features visible in Fig.~\ref{fig:optical_scan}(c.) are correctly identified. The fraction of active-area pixels classified with surface imperfections gives the imperfection area fraction of each SiPM; debris area fraction is also recorded. The model was validated on a held-out tray 
where it correctly identified 95\% of the 43 SiPMs with imperfections. It was then applied to all the imaged SiPMs: 7.7\% were flagged with surface imperfections, and 8.8\% showed at least one pixel of debris.

\begin{figure}[ht!]
    \centering
    \includegraphics[width=1\linewidth]{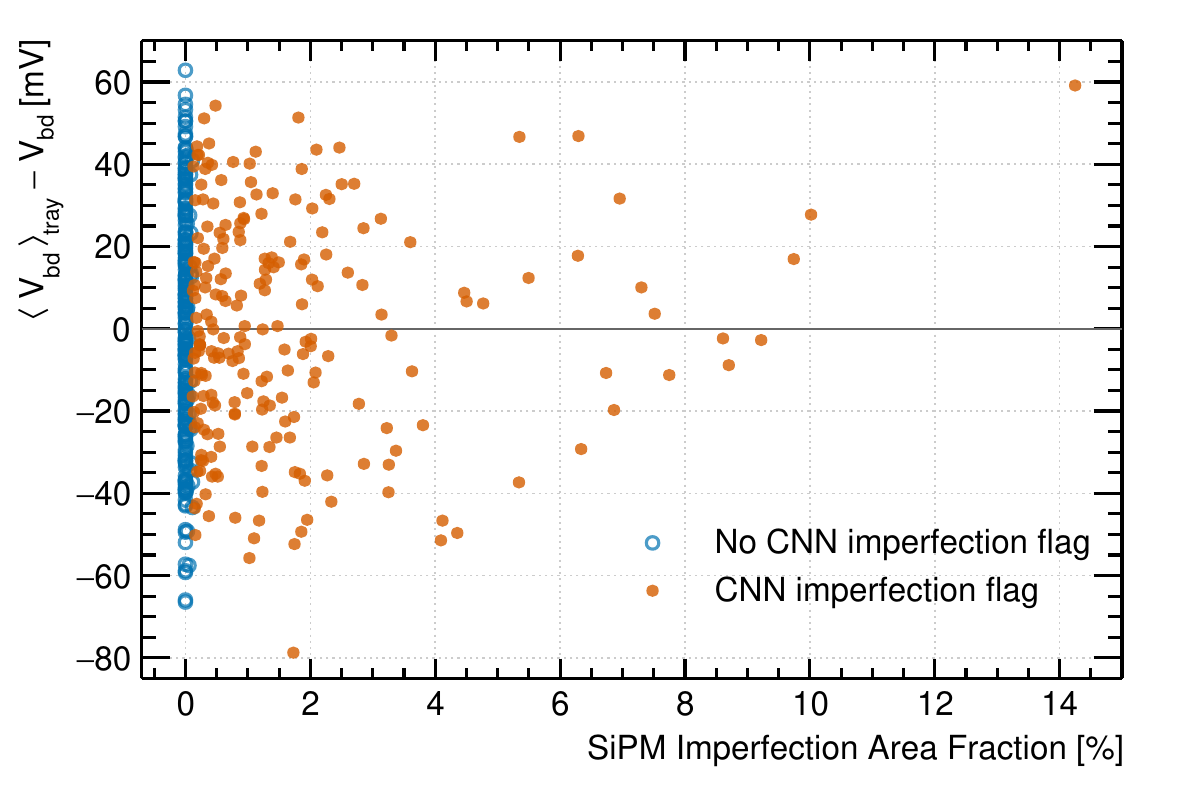}
   
    \caption{Deviation of the temperature-corrected SPS breakdown voltage from the tray mean,
  $\langle V_{\mathrm{bd}} \rangle_{\mathrm{tray}} - V_{\mathrm{bd}}$,
  as a function of imperfection area fraction for 460 SiPMs from 
  a tray with known handling damage. SiPMs without an imperfection flag are shown as open blue circles, and SiPMs flagged by the CNN as filled orange circles.}
    \label{fig:optical_scan_results}
\end{figure}

Imperfections confined to the epoxy window are not expected to change the breakdown voltage, so comparing the CNN results with the measured breakdown voltages tests whether any imperfections extend to the sensor itself. Fig.~\ref{fig:optical_scan_results} shows the deviation of the SPS breakdown voltage from the tray mean as a function of the imperfection area fraction for a specific tray 
with known handling damage: 217 of its 460 SiPMs (47\%) are flagged, with imperfection areas up to 14.3\%. 

Flagged and unflagged SiPMs show the same spread in SPS breakdown voltage, and no correlation with the imperfection area is observed. This is expected, since most imperfections are scratches or bubbles in the epoxy window rather than damage to the sensor itself. Therefore, no SiPMs are excluded from analysis in Sec.~\ref{sec:results} on the basis of surface imperfections.

\section{Summary and Conclusions} \label{sec:conclusions}

We have developed an automated, generally applicable characterization setup for silicon photomultipliers built around a
robotic probe head with camera-based alignment and contact
detection. Combined with a temperature-controlled dark box, a pulsed LED source, and a custom FPGA-based digitizer, the robot measures a full tray of 460 SiPMs in a single
unattended run. This automation has enabled the testing of $\mathcal{O}(10^{4})$ Hamamatsu S14160-1315PS SiPMs for the ePIC LFHCal to-date, a sample size that would be impractical with manual testing.

The reproducibility and systematic uncertainties of the setup were characterized; repeated measurements give a reproducibility of 12~mV for the SPS breakdown voltage and 1.7-2.8~mV for the IV methods. All breakdown voltages were corrected to 25$^\circ$C using the manufacturer's temperature coefficient. The breakdown voltages extracted from single-photon spectra and with six IV methods are tightly correlated; all methods agree with that quoted by the manufacturer within $\pm 0.5$ V. Accounting for systematic effects of the setup, $\ge 95\%$ of SiPMs are within $\pm 50$ mV of the tray average and all SiPMs sit within $\pm 75$ mV, excepting a single outlier which deviates by 97 mV. 

We also introduced an automated optical inspection system that uses a CNN to identify surface imperfections and debris. It flagged 7.7\% of the imaged SiPMs for surface imperfections and 8.8\% for debris, and no correlation was found between the imperfection area and the breakdown voltage. 

Temperature-dependent measurements of the dark count rate and dark current are also possible with this setup and will be reported in future work.

\section*{Acknowledgments}
We are grateful for the support of the U.S. Department of Energy, Office of Science, Office of Nuclear Physics and thank the ePIC collaboration for the opportunity to perform a detailed study of a large SiPM sample, present results within internal collaboration meetings and gather helpful feedback from instrumentation experts. The Debrecen group is supported by Project no. 2024-1.2.3-HU-RIZONT-2024-00105 implemented with the support provided by the Ministry of Science and Technology of Hungary from the National Research, Development and Innovation Fund, financed under the 2024-1.2.3-HU-RIZONT funding scheme. H.C., P.G., R.H., I.M., and E.P. acknowledge funding by the Office of Nuclear Physics of the U.S. Department of Energy under Award No.~DE-SC0004168. I.M. acknowledges additional support from the Center for Frontiers in Nuclear Science at Stony Brook University and Brookhaven National Laboratory. M.N. acknowledges funding by the Yale STARS program supported by the Yale College Dean's Office. J.Y.L. thanks the HARPS program organizers of Hopkins School for encouraging him to participate in  summer research. 

\section*{Data Availability Statement}
Due to their large size, the data that support the findings of this study are not deposited in a public repository, but are available from the corresponding author upon reasonable request.

\section*{Declaration of generative AI and AI-assisted technologies in the manuscript preparation process}
During the preparation of this work, the authors used Claude (Anthropic) and ChatGPT (OpenAI) to support code development and to suggest language edits. After using these tools, the authors reviewed and edited the content as needed and take full responsibility for the content of the published article.

\appendix
\setcounter{figure}{0}
\setcounter{table}{0}
\section{Alternative Approach to the Third Derivative Method}
\label{appendix:third_derivative}
As was mentioned in Sec.~\ref{subsec:IV_breakdown_determination}, the extracted IV curves could not be reliably fit against the model outlined by Eqn.~\ref{eq:third_deriv_function}. Altering the voltage resolution, range, or measurement time did not improve the fit convergence. Specifically, for all attempted fits, parameters in the fitting space were found to be highly correlated, giving a fit covariance matrix $\sigma_{ij}$ with elements close to $\pm 1$ in every entry. This reflects a weakly convex/nearly flat fitting space, where the alteration of any one parameter can be balanced by changes in the other to produce a similar fit quality. 

It was realized that the flatness of the fitting space is not due to the measurement resolution or range, but is an intrinsic feature of the model~\cite{Nagy:2016mfv} itself for \sipmmodel\ SiPMs. For any set of parameters $\{A, V_{01}, \sigma, h\}$ Eqn.~\ref{eq:third_deriv_function} contains exactly two peaks which are the global extrema, with coordinates labeled $(V_+,h_+),\, (V_-,h_-)$. The ratio $h_+/h_-$ in the model can be evaluated analytically via Eqn.~\ref{eq:third_deriv_function}, and expressed in terms of only the dimensionless parameter $z = h / \sigma$,
\begin{equation}\label{eq:appendix_hratio}
    \frac{h_+}{h_-} = - \left(1 + \frac{2}{z^2}\left(1 + \sqrt{1 + z^2}\right)\right) \exp\left[ \frac{2}{z^2}\left(1 + \sqrt{1 + z^2}\right) \right].
\end{equation}
This function is monotonically increasing over the domain $z \in (0, \infty)$, and can be mapped bijectively onto the range $h_+/h_- \in (-\infty, -1)$. Any ratio $h_+/h_- < -1$ corresponds to a unique value of $z = h / \sigma$. This then provides a deterministic alternative to fitting to extract the parameters $\{A, V_{01}, \sigma, h\}$:
\begin{itemize}
    \item The 3rd derivative curve $\rmd^3 I / \rmd V^3$ is estimated using a Savitzky-Golay filter~\cite{Savitzky:1964}. 

    \item The positive $(V_+, h_+)$ and negative $(V_-, h_-)$ peaks of the third derivative curve are obtained by fitting a Gaussian peak in the neighborhood of each peak of the curve. A nominal range of $\pm 3$ data points is chosen as the neighborhood.

    \item The value of $z$ is extracted numerically by inverting Eqn.~\ref{eq:third_deriv_function} from the measured $h_+/h_-$, using Brent's root finding algorithm~\cite{Brent:1973}. 

    \item Once $z$ is extracted, the parameters $\{A, V_{01}, \sigma, h\}$ are given uniquely in terms of $V_+, V_-, h_+, h_-, z$ by solving four independent equations in four unknowns,
    \begin{equation}\label{eq:param_A}
        A = \frac{1}{z} e^{1/z^2} \sqrt{-4 e \, h_+ \cdot h_-},
    \end{equation}
    \begin{equation}\label{eq:param_V}
        V_{01} = \frac{V_+ + V_-}{2} - \frac{(V_+ - V_-)}{2\sqrt{1 + z^2}},
    \end{equation}
    \begin{equation}\label{eq:param_sigma}
        \sigma = \frac{z(V_+ - V_-)}{2\sqrt{1 + z^2}},
    \end{equation}
    \begin{equation}\label{eq:param_h}
        h = \sigma z = \frac{z^2(V_+ - V_-)}{2\sqrt{1 + z^2}}.
    \end{equation}
\end{itemize}
We label this method ``peak fixing.''

This method accurately provides the unique parameters that pass through each peak, and provides very reasonable fits to the third derivative data overall. As a test of the peak fixing method, the peak positions of the IV curve shown in Ref.~\cite{Nagy:2016mfv} were estimated from the figure, and the extracted parameters are compared against those shown in the paper. The comparison can be seen in Tab.~\ref{tab:appendix_fixpeak_comparison}, which shows a strong agreement in the relevant parameters, namely $V_{01}, h$, that are quoted in the reference. This agreement verifies the procedure, and enables us to extract values for the 3rd derivative method for our \sipmmodel\ SiPMs.

\begin{table}[ht]
    \centering   
    \fontsize{9.5pt}{13pt}\selectfont
    \begin{tabular}{c|c|c}
    \hline
        Parameter & Peak Fixing & Fit \\
        \hline
          $z$ & 0.21 & - \\
        $A$ & $1.3\cdot 10^{-5}$ & - \\
        $V_{01}$ & 65.57 & 65.54 \\
        $\sigma$ & 0.21 & - \\
        $h$ & 1.01 & 1.00 \\
        \hline
    \end{tabular}
    \caption{Comparisons of results from our peak fitting method  to those from the  fitting procedure for Hamamatsu type MPPC S12572-015P SiPM data displayed in Ref.~\cite{Nagy:2016mfv}. Parameters denoted by a hyphen were not provided in the reference.}
    \label{tab:appendix_fixpeak_comparison}
\end{table}

\begin{figure}[ht!]
    \centering
    \includegraphics[width=0.9\linewidth]{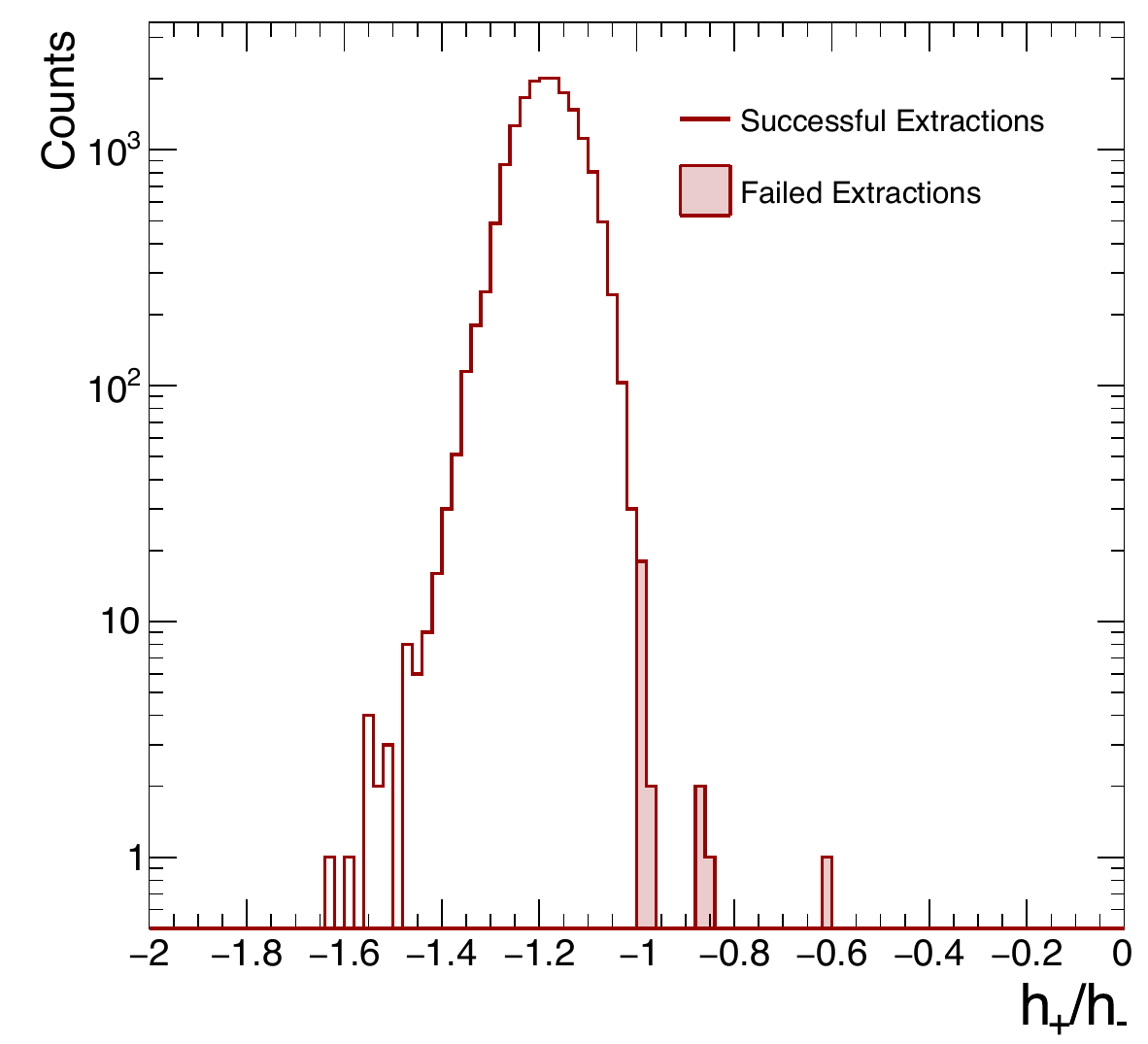}
    \caption{Distribution of ratios $h_+ / h_-$ obtained from peak fixing in the third derivative model data for \sipmnumber\ total \sipmmodel\ SiPMs. ``Failed fits'' are those for which $h_+ / h_- \ge -1$, and are shown in the shaded histogram.}
    \label{fig:appendix_hratio_histogram}
\end{figure}

This model additionally illuminates why the fitting for type \sipmmodel\ SiPMs fails: the ratio of peak heights for these SiPMs in the third derivative is very near the asymptote of Eqn.~\ref{eq:appendix_hratio}, $h_+ / h_- \approx -1$, as can be seen in the sample SiPM of Fig.~\ref{fig:IV_methods_illustration}, where the ratio of peak heights is $h_+ / h_- = -1.11$, corresponding to $z = 39.4$. In this region, a very small change in peak heights $h_+ / h_-$ will dramatically change $z = h / \sigma$; or equivalently, a dramatic change in $h$ and/or $\sigma$ will result in curves that change very little, giving the fitter very little real discriminating power. The distribution of peak ratios $h_+ / h_-$ for the \sipmmodel\ SiPMs measured in this study can be seen in Fig.~\ref{fig:appendix_hratio_histogram}. This distribution has a mean value of -1.18 and standard deviation 0.066, with a total of 43/\sipmnumber\ SiPMs sitting outside the allowed boundary $h_+ / h_- \ge -1$. These SiPMs are marked as ``failed fits'' and not included in the remaining analysis. This is in dramatic contrast to the SiPMs studied in Ref.~\cite{Nagy:2016mfv}, for which $h_+ / h_-  \approx -2$ is readily described by the model.

The appearance of this feature can be interpreted in the context of the fundamental basis for the third derivative model, discussed in Ref.~\cite{Nagy:2016mfv}. In this picture, the SiPM IV can be described by a convolution of a single-cell IV response $I_{\rm cell}(V)$ and a distribution $D_{01}(V)$ of cells as they exist as pixels within a SiPM. Taking the third derivative of this convolution gives, under certain assumptions about the single-cell response, 
\begin{equation}
    \frac{\rmd^3 I}{\rmd V^3} = D_{01}(V) + \frac{h}{2} \frac{\rmd D_{01}}{\rmd V}.
\end{equation}
The model, Eqn.~\ref{eq:third_deriv_function}, is then obtained by assuming that $D_{01}(V)$ is a Gaussian distribution. As is shown above, this assumption restricts to curves for which $|h_-| < h_+$, and is \textit{fundamentally incapable} of describing SiPMs for which $|h_-| \ge h_+$. This indicates that the choice of a Gaussian for $D_{01}(V)$ is physically incompatible with \sipmmodel\ SiPMs. More study is necessary to understand if there is a common functional form that can be applied to all SiPM models. 

\bibliographystyle{elsarticle-num}
\bibliography{example}

\end{document}